\documentclass[a4paper,fleqn]{cas-sc}

\usepackage[numbers,sort&compress]{natbib}
\usepackage{enumitem}
\usepackage{float}
\usepackage{pifont}
\usepackage{multirow,makecell}
\usepackage[skins]{tcolorbox}
\usepackage{xcolor}
\usepackage{listings,amsfonts}
\usepackage{caption}
\usepackage{subcaption}
\usepackage[english]{babel}
\usepackage{threeparttable}
\usepackage{bbding}
\usepackage{graphicx}
\usepackage{booktabs}
\usepackage{longtable}
\usepackage[linesnumbered,ruled,vlined]{algorithm2e}
\usepackage{hyperref}
\usepackage{amsmath}
\usepackage{array}
\usepackage{algpseudocode}
\usepackage{colortbl}
\usepackage{tabularx}
\usepackage{etoolbox}
\usepackage{tikz}
\usepackage{soul}
\usepackage{wasysym}

\newcommand{\find}[1]{
\begin{tcolorbox}[
  leftrule=0.5mm,
  toprule=0mm,
  bottomrule=0mm,
  left=0.7pt,
  right=0.7pt,
  top=0.2pt,
  bottom=0.2pt
]
\em #1
\end{tcolorbox}
}

\makeatletter
\patchcmd{\@autoref}{\begingroup}{}{}{}
\makeatother

\addto\extrasenglish{%
}

\AtEndPreamble{

    \hypersetup{
        colorlinks=true,
        linkcolor=purple,
        anchorcolor=purple,
        citecolor=purple,
        filecolor=purple,
        urlcolor=purple
    }
}

\begin{document}

\let\WriteBookmarks\relax

% --------------------
% Title
% --------------------

\shorttitle{From Design Choices to Engineering Risks}

\shortauthors{Zhai et al.}

\title[mode=title]{From Design Choices to Engineering Risks:
A Large-Scale Empirical Study of Best Practices and Code Smells
in Developer-Facing Open-Source Agent Frameworks}

% --------------------
% Authors
% --------------------

% 1. Yibo Zhai
\author[1]{Yibo Zhai}
\ead{zhaiyibo@mails.cuc.edu.cn}

% 2. Shenao Wang
\author[2]{Shenao Wang}
\ead{shenaowang@hust.edu.cn}

% 3. Junjun Si -- Corresponding author
\author[1]{Junjun Si}
\cormark[1]
\ead{sijunjun@cuc.edu.cn}

% 4. Yanjie Zhao
\author[2]{Yanjie Zhao}
\ead{yanjie_zhao@hust.edu.cn}

% 5. Weiguo Lin
\author[1]{Weiguo Lin}
\ead{linwei@cuc.edu.cn}

% 6. Haoyu Wang
\author[2]{Haoyu Wang}
\ead{haoyuwang@hust.edu.cn}

% --------------------
% Affiliations
% --------------------

\affiliation[1]{
    organization={Communication University of China},
    city={Beijing},
    country={China}
}

\affiliation[2]{
    organization={Huazhong University of Science and Technology},
    city={Wuhan},
    country={China}
}

% --------------------
% Corresponding author
% --------------------

\cortext[1]{Corresponding author}

\begin{abstract}
The rapid development of Large Language Models (LLMs) has accelerated the adoption of LLM agents in software engineering, data analysis, information retrieval, and autonomous tasks. Popular open-source frameworks such as LangChain have become important development kits for building LLM agents. However, existing research has mainly examined LLM agents from the perspectives of safety, security, and performance, leaving limited empirical evidence on how the underlying frameworks shape agent construction practices, downstream adoption, and quality risks. To address this gap, we present a large-scale empirical study of practices and code smells in open-source LLM agent projects. We collected 116 candidate agent frameworks, identified 10 popular frameworks, and characterized them through popularity analysis, repository maintenance, and lifecycle analysis. We synthesize 14 agent-construction best practices from official documentation, API references, and public guidance, and operationalize seven into 10 observable code smell patterns. We then compare framework support and analyze 15,042 framework-project observations from 73,014 repositories, corresponding to 13,002 deduplicated reported downstream projects. Results show uneven framework support, with LangGraph achieving the highest aggregate score, followed by LangChain and CrewAI. Downstream code smells are widespread: 96.79\% of reported projects contain at least one code smell, 75.33\% contain at least two, and 4.38\% contain four or more.
\end{abstract}

% \begin{CCSXML}
% <ccs2012>
%   <concept>
%     <concept_id>10002978.10003006.10003007</concept_id>
%     <concept_desc>Security and privacy~Software security engineering</concept_desc>
%     <concept_significance>500</concept_significance>
%   </concept>
% </ccs2012>
% \end{CCSXML}

% \ccsdesc[500]{Security and privacy~Software security engineering}

\maketitle

\section{Introduction}

Large Language Models (LLMs) have accelerated the development of autonomous agents that can plan, invoke tools, maintain context, and interact with external environments across software engineering~\cite{hou2024llm4se}, code understanding~\cite{daye2024llmcodeunderstanding}, information retrieval~\cite{wang2024ala}, and decision-support tasks~\cite{wang2024agentsinse}. As these systems become more complex, developers increasingly rely on open-source agent frameworks rather than building agent infrastructure from scratch. These frameworks provide reusable abstractions for model access, planning, memory management, tool invocation, multi-agent coordination, runtime control, and monitoring. As of April 2026, more than 100 open-source agent frameworks have been proposed, and widely adopted projects such as LangChain and AutoGPT have attracted substantial community attention~\cite{agentproject2025frameworks,lam2024agentsTable}. Agent frameworks have therefore become an important developer-facing layer through which agentic software is specified, assembled, and reused.

Existing empirical studies have examined LLM agents from multiple perspectives, including task performance~\cite{DBLP:journals/corr/abs-2411-10213}, execution trajectories~\cite{11334353}, developer practices~\cite{DBLP:journals/corr/abs-2512-01939}, testing~\cite{DBLP:journals/corr/abs-2509-19185}, framework bugs~\cite{DBLP:journals/corr/abs-2602-21806}, and security risks~\cite{11334323}. These studies provide important evidence about how agents behave, how developers discuss and test LLM agents, and what risks may arise in agent applications. However, we still lack systematic empirical evidence on the agent-construction practices embodied in open-source frameworks and on whether these practices are followed in downstream projects. 
Their documentation, examples, APIs, and configuration conventions encode assumptions about how agents should be specified, how memory and tools should be organized, and how execution should be controlled and observed. When such practices are incomplete, unevenly supported, or inconsistently adopted, code smells may recur across downstream projects rather than remaining isolated implementation mistakes.

Addressing this gap is challenging because no single evidence source is sufficient on its own. Public engineering and security guidance provides recommended practices beyond any single framework, but such guidance is often written for different scenarios and must be filtered for applicability to open-source agent construction. Framework documentation, APIs, and source-level mechanisms reveal what construction practices frameworks recommend or make available to developers, but they do not show whether these practices are adopted in real projects. Downstream repositories reveal how agents are implemented in practice, but their implementation patterns are difficult to interpret without first establishing the practices that frameworks support or recommend. Our study, therefore, treats agent-construction practice from three linked empirical perspectives: external engineering guidance, framework-level support, and downstream implementation evidence. We conduct a large-scale empirical study of popular open-source LLM agent frameworks, focusing on their ecosystem characteristics, their support for agent-construction best practices, and the observable code smells that appear in downstream projects.

This research aims to answer the following research questions (RQs):

\begin{itemize}[leftmargin=2em]
    \item \textbf{RQ1 (Landscape and Ecosystems):} How are open-source LLM agent frameworks characterized in terms of their ecosystem evolution, maintenance dynamics, and downstream adoption?

    \item \textbf{RQ2 (Best Practices):} What best practices can be identified for agent construction, and how are these practices supported by popular agent frameworks?

    \item \textbf{RQ3 (Code Smells):} How do observable code smells manifest in downstream projects when operationalizable best practices are not followed?
\end{itemize}

Through answering these questions, we provide an empirical account of how open-source agent frameworks are positioned in the current software ecosystem, what construction practices they embody or support, and how violations of operationalizable practices appear in downstream agent projects. At the framework level, our comparison shows that LangGraph achieves the highest aggregate support score across the comparable agent-construction practices examined, followed closely by LangChain and CrewAI, while other frameworks provide more uneven support concentrated on specific dimensions such as model access, memory, runtime resilience, planning, or monitoring. At the downstream-project level, our analysis of 15,042 framework-project observations from a population of 73,014 repositories, corresponding to 13,002 deduplicated reported downstream projects after cross-framework deduplication, shows that code smells are widespread: 96.79\% of deduplicated reported projects contain at least one detected code smell, 75.33\% contain at least two types of code smells, and 4.38\% contain four or more. Frequently observed problems include incomplete agent descriptions, where 92.85\% of repositories with identified agent descriptions miss at least one key component; information-loss memory strategies, where 60.70\% of repositories with detected memory-management mechanisms rely only on trim/delete/truncation-style reduction; missing self-recovery mechanisms, observed in 67.21\% of deduplicated reported projects; missing tool I/O specifications, observed in 55.51\% of repositories with detected tool descriptions; and limited observability, with 85.48\% of deduplicated reported projects lacking any detected observability mechanism provided or supported by popular frameworks. These results reveal a persistent gap between available framework support and downstream construction practice. This article substantially extends our prior LLMSC 2026 WIP paper~\cite{zhai2026engineeringpractices} by reconstructing the datasets, expanding the best-practice synthesis, refining operationalization of code smells and validation, and rerunning the downstream analysis under a stricter repository-level protocol.

\noindent\textbf{Contributions.}
The main contributions of this paper are as follows:

\begin{itemize}[leftmargin=2em]
    \item We identify ten popular open-source LLM agent frameworks from 116 candidate projects via a multi-stage screening method, and characterize their ecosystem visibility, maintenance dynamics, and downstream adoption using a downstream corpus of 73,014 repositories.

    \item We systematically synthesize fourteen best practices for agent construction through an analysis of framework documentation, API specifications, source-level implementation mechanisms, and public engineering and security guidelines. We then evaluate the extent to which prevalent frameworks adhere to these practices.

    \item We operationalize seven best practices into 10 detectable code smell patterns for agent construction, empirically analyze 15,042 framework-project observations corresponding to 13,002 deduplicated reported downstream projects, and characterize the prevalence, distribution, and co-occurrence of the resulting observable code smells.
\end{itemize}

\section{Background}

\subsection{LLM Agents}
LLMs have demonstrated extraordinary capabilities in understanding and generating human language, significantly advancing the field of natural language processing\cite{brown2020languagemodelsfewshotlearners}\cite{touvron2023llamaopenefficientfoundation}. Leveraging their advanced language understanding and generative capabilities, LLMs are increasingly being used as the core reasoning engines in autonomous agent architectures, enabling systems that can perceive, plan, and act in ways that resemble human-like decision-making\cite{schick2023toolformerlanguagemodelsteach}\cite{shen2023hugginggptsolvingaitasks}\cite{shinn2023reflexionlanguageagentsverbal}\cite{qin2023toolllmfacilitatinglargelanguage}. LLM agents are typically designed as modular systems, in which a pre-trained LLM serves as the brain, together with memory~\cite{10.1007/s10664-024-10602-0}, planning~\cite{10.1145/3789595.3789618}, and tool components~\cite{10.1145/3461778.3462029} constituting the four essential parts of the agent. The memory module supports sustained task execution by retaining and retrieving relevant prior interactions or experiences~\cite{10.1145/3706599.3720158}. The planning module enables the agent to transform high-level objectives into a sequence of manageable sub-tasks and to derive corresponding execution strategies~\cite{10.1145/3757374.3771455}. The tool-use module further extends the agent’s capabilities beyond pure language generation by allowing it to interface with external systems and perform environment-grounded operations~\cite{10.1145/3793853.3795760}.

This modular design enables agents to process inputs, plan actions, invoke tools or APIs, and adapt based on intermediate outcomes, thus supporting complex, multi-step tasks such as software automation~\cite{11052788}~\cite{11029425}~\cite{10795625}, web navigation~\cite{10707503}~\cite{10933244}, data extraction~\cite{10604859}~\cite{11065402}, and interactive reasoning\cite{ferrag2025reasoninglimitsadvancesopen}. However, the integration and orchestration of diverse components into a cohesive, scalable, and maintainable LLM agent remain non-trivial~\cite{10.5555/3666122.3669541}. The increasing complexity of tasks and environments intensifies difficulties in managing agent behavior, control flow, and context persistence\cite{baek2025researchagentiterativeresearchidea}\cite{gridach2025agenticaiscientificdiscovery}. These challenges have driven the development of specialized agent frameworks that aim to improve the efficiency of agent development and deployment, reduce implementation complexity, and enhance system robustness.

\subsection{Agent Frameworks}
As LLM agents evolve toward increasingly complex, autonomous, and multi-component systems, the design of robust and scalable agent architectures has emerged as a critical software engineering challenge~\cite{ye2025maslabunifiedcomprehensivecodebase}. Such systems must orchestrate heterogeneous functionalities, including task planning, tool invocation, memory management, and iterative reasoning, often under dynamic and uncertain environments. Implementations of these capabilities are typically brittle, difficult to maintain, and challenging to generalize across application domains.

To address these challenges, agent frameworks have been proposed as a systematic abstraction layer for developing LLM agents. These frameworks encapsulate core agent functionalities—such as planning, tool integration, and memory management—into reusable and modular components~\cite{hu2024dawnguiagentpreliminary}~\cite{liu2024agentdesignpatterncatalogue}~\cite{zhou2024zodiaccardiologistlevelllmframework}. From the perspective of LLM integration, they provide support for diverse deployment options, including locally hosted models as well as gateway-based LLM service providers, thereby lowering the barrier for developers to incorporate LLM capabilities. In terms of planning, these frameworks typically offer conceptual overviews of planning strategies along with reference implementations tailored to their respective architectures. For tool use, they provide standardized interfaces for defining custom tools, as well as mechanisms for integrating external toolkits, often accompanied by detailed documentation of supported tools. Regarding memory, most frameworks implement both short-term and long-term memory modules, enabling developers to select appropriate memory strategies based on application requirements. By structuring these functionalities into well-defined modules, agent frameworks enable developers to construct LLM agents in a more systematic, scalable, and maintainable manner, aligning with established principles of software modularization and component-based system design~\cite{wu2025agenticreasoningreasoningllms}~\cite{lu2025octotoolsagenticframeworkextensible}.

As of April 2026, more than 100 agent frameworks have been proposed on open-source platforms, providing developers with increasingly accessible means to build autonomous agents~\cite{lam2024agentsTable}~\cite{agentproject2025frameworks}. Notably, widely adopted frameworks such as LangChain and AutoGPT have collectively accumulated over 100,000 stars on GitHub, with this number continuing to grow. Although these frameworks differ in their design choices and underlying mechanisms, they have significantly improved development efficiency and fostered the rapid expansion of the agent ecosystem. At the same time, the growing number and diversity of available frameworks pose new challenges for both researchers and practitioners~\cite{du2024llmssimulatestandardizedpatients}. Existing frameworks vary considerably in their architectural assumptions, extensibility, supported execution patterns, and degree of engineering maturity. Such differences make it difficult to understand their relative strengths, limitations, and suitability for different application scenarios. Consequently, a systematic examination of agent frameworks is increasingly necessary, not only to help developers make informed adoption decisions but also to clarify the design space of agent systems and to guide the future development of more robust, scalable, and reusable agent infrastructures.

\subsection{Empirical Studies on LLM Agents}

\begin{table}[t]
\centering
\caption{Comparison of Empirical Studies on LLM Agents.}
\label{tab:related_empirical_agent_studies}
\small
\setlength{\tabcolsep}{5pt}
\renewcommand{\arraystretch}{1.12}
\resizebox{0.8\linewidth}{!}{%
\begin{threeparttable}
\begin{tabular}{lcccc}
\toprule
\textbf{Study} &
\makecell{\textbf{Agent}\\\textbf{Frameworks}} &
\makecell{\textbf{Cross-Framework}\\\textbf{Analysis}} &
\makecell{\textbf{Projects}\\\textbf{Identification}} &
\makecell{\textbf{Construction Practices}\\\textbf{/ Code Smells}} \\
\midrule
Meng et al.~\cite{DBLP:journals/corr/abs-2411-10213} & $\times$ & $\times$ & $\times$ & $\times$ \\
Bouzenia and Pradel~\cite{11334353} & $\times$ & $\times$ & $\times$ & $\times$ \\
Shen et al.~\cite{11334323} & $\times$ & $\times$ & \checkmark & $\times$ \\
Wang et al.~\cite{DBLP:journals/corr/abs-2512-01939} & \checkmark & \checkmark & $\times$ & $\times$ \\
Zhu et al.~\cite{DBLP:journals/corr/abs-2602-21806} & \checkmark & \checkmark & $\times$ & $\times$ \\
Hasan et al.~\cite{DBLP:journals/corr/abs-2509-19185} & \checkmark & \checkmark & \checkmark & $\times$ \\
\textbf{Our study} & \checkmark & \checkmark & \checkmark & \checkmark \\
\bottomrule
\end{tabular}
\begin{tablenotes}[para,flushleft]
\footnotesize
\end{tablenotes}
\end{threeparttable}%
}
\end{table}

Recent empirical studies have examined LLM agents from several software engineering perspectives. Meng et al.~\cite{DBLP:journals/corr/abs-2411-10213} conducted an empirical study of LLM agents for automated bug fixing and analyzed how agent workflows affect repair outcomes; however, their focus is on task-level repair performance rather than on the framework mechanisms used to construct agents. Bouzenia and Pradel~\cite{11334353} studied thought-action-result trajectories of software engineering agents and identified recurring behavioral patterns in agent executions; however, their analysis centers on runtime trajectories rather than on the construction guidance encoded in agent frameworks. Yin et al.~\cite{DBLP:journals/corr/abs-2511-00872} evaluated multiple agent frameworks on code-centric software engineering tasks and compared their performance, cost, and execution behavior; however, such benchmark-oriented evaluation does not explain how framework abstractions support or constrain recommended construction practices. Wang et al.~\cite{DBLP:journals/corr/abs-2512-01939} investigated developer practices in AI agent frameworks using developer discussions and framework characteristics; however, their study does not systematically derive agent-construction best practices from documentation, APIs, source-level mechanisms, and public engineering guidance. 

Other empirical studies have focused on testing, bugs, and security risks in LLM agents. Hasan et al.~\cite{DBLP:journals/corr/abs-2509-19185} studied testing practices in open-source AI agent frameworks and agentic applications, showing how developers test tools, workflows, and other deterministic components; however, testing practices alone do not reveal whether frameworks provide sufficient construction support for memory, agent description, recovery, monitoring, and related concerns. Zhu et al.~\cite{DBLP:journals/corr/abs-2602-21806} analyzed bugs in modern LLM agent frameworks and characterized their symptoms and root causes; however, their focus is on framework defects rather than code smells in downstream projects caused by incomplete or improper adoption of recommended practices. Shen et al.~\cite{11334323} measured vulnerabilities and mitigation trade-offs in LLM agent applications; however, their analysis focuses on security debt rather than a broader set of construction practices and observable engineering risks. Recent studies of agent skills further reveal vulnerabilities and malicious behaviors in third-party agent extensions~\cite{DBLP:journals/corr/abs-2601-10338}~\cite{DBLP:journals/corr/abs-2602-06547}; however, these studies focus on agent-skill ecosystems rather than on general-purpose agent frameworks and their downstream project usage. \autoref{tab:related_empirical_agent_studies} summarizes the scope differences between our study and prior empirical studies on LLM agents.

In contrast, our study focuses on the framework-mediated construction layer of LLM agents. We synthesize agent-construction best practices from framework documentation, API, and source-level evidence, and public engineering or security guidance; compare how popular open-source agent frameworks support these practices; and further examine how operationalizable practice violations manifest as code smells in downstream repositories. This perspective complements prior empirical studies by connecting framework-level design support, recommended construction practices, and observable engineering risks in real-world open-source agent development.

\begin{figure}[pos=!htbp]
\centering
\resizebox{0.8\linewidth}{!}{%
\includegraphics{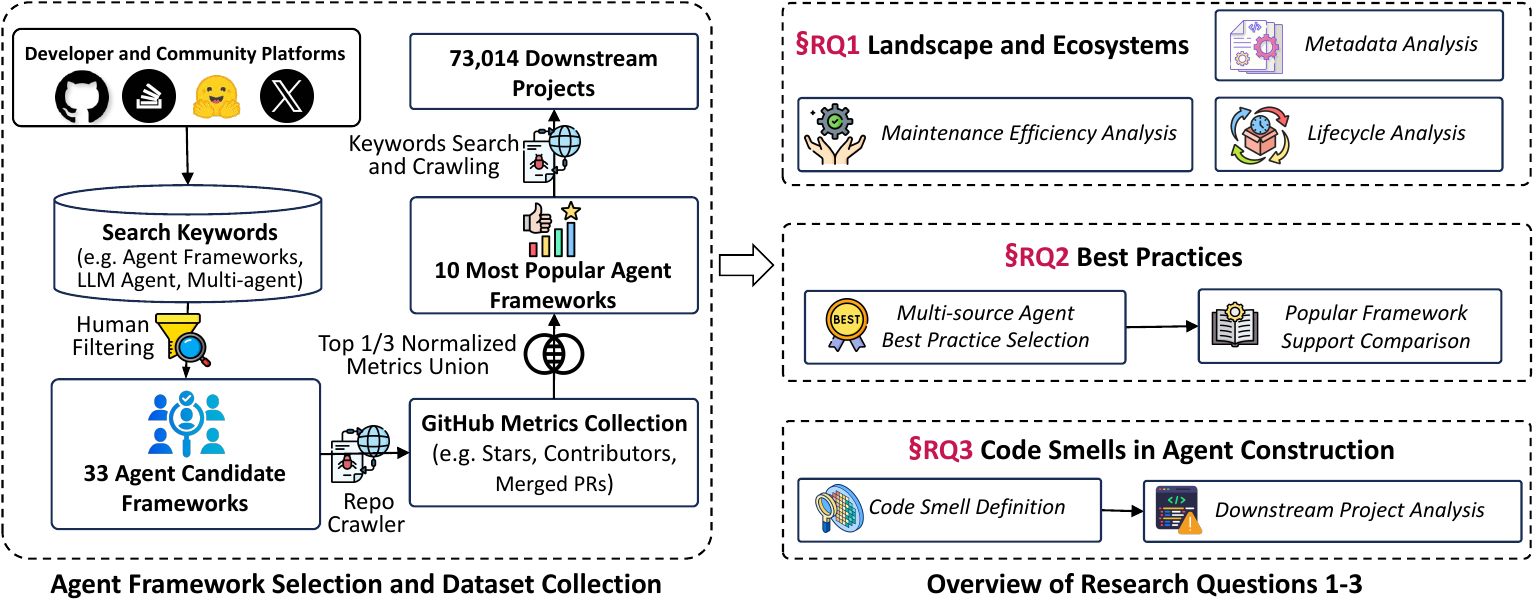}
}
\caption{Overview of the Study Design.}
\label{fig:overview}
\end{figure}
\section{Methodology and Dataset Construction}
This section outlines the multi-level empirical design used to study open-source LLM agent frameworks, as summarized in \autoref{fig:overview}. We first identify representative agent frameworks and construct a downstream repository dataset, and then use these data to support three analyses: framework-level ecosystem characteristics, framework support for agent-construction practices, and code smells in downstream projects. The following subsections describe the framework selection and dataset construction procedures that provide the empirical basis for the subsequent analyses.

\subsection{Representative Agent Frameworks Identification}

\noindent \textbf{Candidate Collection.} To ensure a comprehensive and systematic selection of frameworks for this study, we employed a multi-stage screening methodology, as shown in \autoref{tab:framework_selection_process}. We first collected 116 candidate open-source agent development frameworks from multiple authoritative sources, including curated lists on GitHub (e.g., ``Awesome Agents''), community-maintained directories, and recent technical literature. We further supplemented this initial pool through GitHub keyword searches using terms such as ``Agent framework'', ``LLM agent'', and ``Multi-agent system'' to improve the completeness of the candidate set.

\begin{table}[H]
\centering
\caption{Framework selection process.}
\label{tab:framework_selection_process}
\resizebox{0.8\linewidth}{!}{%
\begin{tabular}{@{}l c@{}}
\toprule
\textbf{Selection Stage} & \textbf{Number of Agent Frameworks} \\
\midrule
Initial candidate pool & 116 \\
After excluding non-framework projects & 33 \\
After filtering by stars $>$ 1,000 & 26 \\
After top 1/3 normalized metrics union & 10 \\
\bottomrule
\end{tabular}%
}
\end{table}
\noindent \textbf{Screening and Ranking.} We applied several exclusion criteria to remove projects that were not suitable for framework-level analysis, including repositories not directly focused on agent development, model training libraries, workflow orchestrators without inherent agentic capabilities, no-code or low-code platforms without reusable programming abstractions, deprecated projects, and projects without significant maintenance activity for more than one year. This screening process yielded 33 candidate frameworks for quantitative evaluation. We then evaluated these frameworks using three GitHub-based indicators that capture complementary dimensions of project visibility, adoption, and collaborative development: Stars, as a proxy for community attention; Forks, as an indicator of developer adoption; and Merged Pull Requests, as a measure of collaborative development activity. These GitHub project metrics are absolute counts and are therefore strongly influenced by project lifespan. We normalized them by dividing each count by the project's lifespan in months. For each of the three age-normalized metrics, we ranked the eligible frameworks and selected the top third. We then took the union of these three sets, yielding 10 frameworks for in-depth analysis.

\noindent \textbf{Manual Audit.} We conducted a manual audit of the selected frameworks to ensure that the final set was suitable for both framework-level comparison and downstream-project analysis. The audit considered whether each project provides reusable agent-construction abstractions, maintains accessible documentation and examples, exposes identifiable downstream usage, and remains relevant to contemporary LLM-based agent development. Frameworks that were primarily application templates, deployment platforms, narrow domain tools, or lacked sufficient downstream dependency signals were excluded at this stage. Through this process, we selected the final ten popular frameworks for in-depth analysis.

\subsection{Dataset Construction}
\label{sec:dataset_construction}

\noindent \textbf{Dataset Purpose.} After selecting the ten agent frameworks, we constructed a downstream repository dataset to characterize their real-world adoption and support downstream code smell analysis. Downstream repositories provide an empirical view of how frameworks are reused in practice, complementing repository-level popularity indicators such as stars and forks. They also allow us to examine whether framework-supported construction practices are reflected in real-world agent implementations.

\noindent \textbf{Repository Retrieval and Filtering.} The dataset construction process consisted of three stages. First, we conducted targeted GitHub code searches using framework-specific import statements and package names to identify repositories that contained concrete framework usage rather than superficial textual mentions. These searches focused on source files, such as \texttt{.py} scripts and configuration files, to increase the likelihood that the retrieved repositories contained executable agent implementations. Second, we extracted repository metadata and supplemented the search results with dependency information from GitHub's dependency graph, which helped capture both explicit import-based usage and dependency-level adoption. Third, we filtered the collected repositories to remove irrelevant, inactive, and duplicate items. Only repositories that demonstrated meaningful framework use and development activity were retained.

\begin{table}[H]
    \centering
    \caption{GitHub and Downstream Repository Statistics of Popular Agent Frameworks.}
    \resizebox{0.8\linewidth}{!}{%
    \begin{tabular}{lcccccc}
        \toprule[1.2pt]
        \textbf{Framework} &
        \textbf{Stars} &
        \textbf{Forks} &
        \textbf{Contributors} &
        \textbf{Merged PRs} &
        \textbf{Repos Found} &
        \textbf{Repos $>100$ Stars} \\
        \midrule
        LangChain        & 121,916 & 20,101 & 3,821 & 15,542 & 29,387 & 1,018 \\
        LangGraph        & 22,130  & 3,901  & 277   & 3,276  & 16,517 & 314  \\
        CrewAI           & 41,376  & 5,544  & 283   & 1,227  & 8,687  & 127  \\
        LlamaIndex       & 45,811  & 6,629  & 1,731 & 7,372  & 8,301  & 304  \\
        AutoGen          & 52,512  & 7,986  & 559   & 2,534  & 4,208  & 116  \\
        Haystack         & 23,615  & 2,520  & 323   & 4,455  & 3,687  & 112  \\
        Semantic Kernel  & 26,849  & 4,392  & 429   & 5,375  & 1,428  & 43   \\
        CAMEL            & 15,033  & 1,661  & 190   & 1,637  & 353    & 28   \\
        AutoGPT          & 180,295 & 46,180 & 784   & 3,637  & 228    & 13   \\
        MetaGPT          & 60,658  & 7,487  & 112   & 672    & 218    & 12   \\
        \bottomrule[1.2pt]
    \end{tabular}%
    }
    \label{tab:repo_stats_total_sorted}
\end{table}

\noindent \textbf{Dataset Usage.} This process produced 73,014 framework--repository pairs across the ten popular frameworks. We use this full downstream corpus for the ecosystem-level analyses in RQ1, including downstream adoption and lifecycle characterization. For RQ2, the selected frameworks provide documentation, API, example, and source-level evidence for comparing framework support for agent-construction practices. For the repository-level code smell analysis in RQ3, we further use a stratified sampling design for this corpus, with each framework ecosystem treated as a separate stratum, because several code smell detectors require source-level extraction, framework-specific usage analysis, and semantic validation. The detailed sampling strategy is described in \autoref{sec:rq3}.

\noindent \textbf{Repository Statistics.} \autoref{tab:repo_stats_total_sorted} summarizes the downstream repository statistics of the identified ten popular agent development frameworks. Frameworks such as LangChain and LangGraph occupy a leading position in terms of overall downstream ecosystem size, while LlamaIndex, CrewAI, and AutoGen also maintain a relatively strong presence. In contrast, frameworks such as CAMEL and MetaGPT exhibit relatively small downstream impact in terms of ecosystem size and the number of high-profile projects. These repository statistics provide an empirical basis for RQ2 and RQ3, where we examine framework-supported construction practices and code smells in downstream projects.

\section{Empirical Analysis}
\subsection{RQ1: Landscape and Ecosystems of Open-source Agent Frameworks}
\subsubsection{Popularity Analysis}

\begin{figure}[pos=!htbp]
    \centering
    \resizebox{0.6\linewidth}{!}{%
    \includegraphics{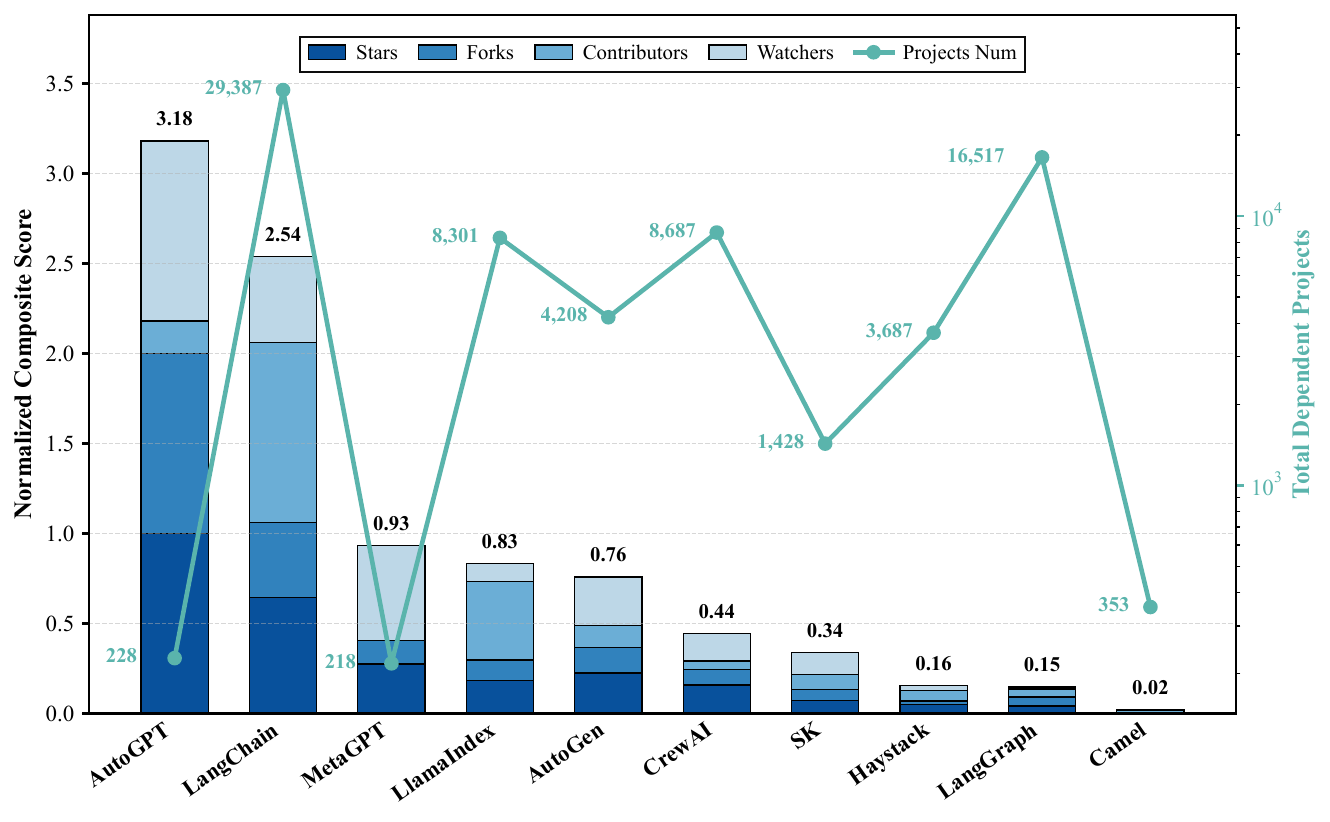}
    }
    \caption{Ecosystem Visibility and Downstream Adoption of Popular Agent Frameworks.}
    \label{fig:Popularity}
\end{figure}

We conducted a comparative analysis of repository-level visibility and downstream adoption for popular agent frameworks. To quantify repository visibility, we define a descriptive popularity score that aggregates four GitHub metrics. Let $\mathcal{M}=\{S,F,C,W\}$, where $S$, $F$, $C$, and $W$ denote Stars, Forks, Contributors, and Watchers, respectively. Specifically, each metric is first normalized using min-max normalization, and the normalized values are then summed with equal weights, as shown in \autoref{eq:popularity_score}. We plot this score together with the number of downstream repositories, which serves as a proxy for ecosystem penetration and practical reuse. The results are presented in \autoref{fig:Popularity}. They show that LangChain is the most widely adopted framework in downstream repositories, whereas AutoGPT has the highest repository visibility but much lower downstream reuse. LlamaIndex, CrewAI, and LangGraph also show notable adoption, indicating that community popularity and practical ecosystem penetration do not always align.

\begin{equation}
\mathrm{PopularityScore}_i =
\sum_{m \in \mathcal{M}}
\frac{x_{i,m}-\min_j x_{j,m}}{\max_j x_{j,m}-\min_j x_{j,m}} .
\label{eq:popularity_score}
\end{equation}

\subsubsection{Repository Maintenance}

\begin{figure}[pos=!htbp]
    \centering
    \resizebox{0.6\linewidth}{!}{%
    \includegraphics{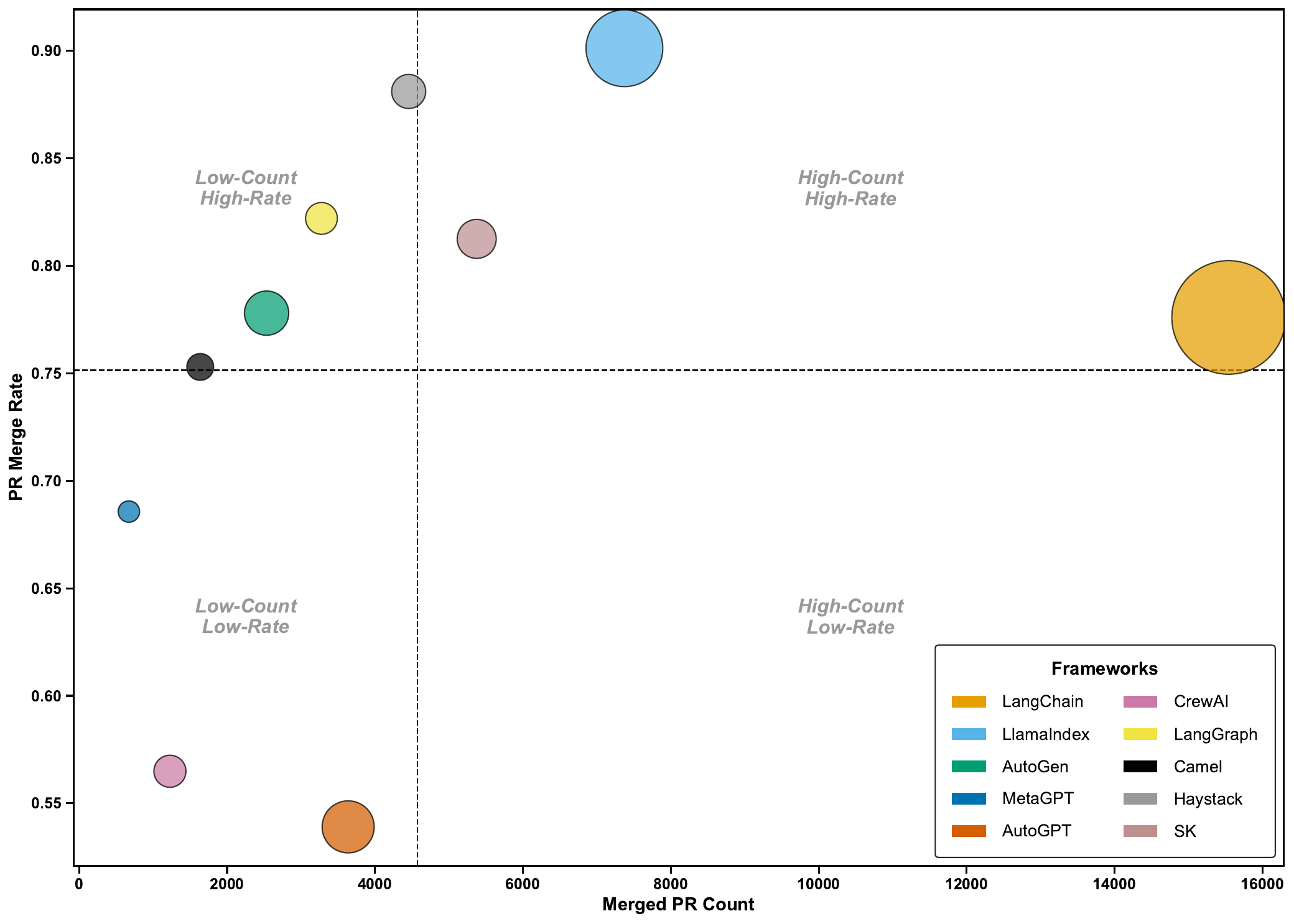}
    }
    \caption{Repository Maintenance Efficiency of Popular Agent Frameworks.}
    \label{fig:Governance}
\end{figure}

We analyzed repository maintenance from two dimensions: the number of merged pull requests and the pull-request merge rate, with contributor count used as an additional scale indicator. The results are presented in \autoref{fig:Governance}. In the figure, the vertical and horizontal reference lines divide the frameworks into four quadrants based on the median merged pull-request count and median pull-request merge rate among the ten frameworks. The upper-right quadrant represents frameworks with both high collaborative throughput and high merge efficiency, while the lower-left quadrant indicates weaker maintenance activity on both dimensions. The results show that LangChain and LlamaIndex exhibit stronger contribution integration, combining relatively high merged pull-request counts with high merge rates. In contrast, some highly visible frameworks, such as AutoGPT, show weaker maintenance efficiency, suggesting that public attention does not necessarily translate into sustainable contribution integration.

\subsubsection{Lifecycle Analysis}

\begin{figure}[pos=!htbp]
    \centering
    \resizebox{0.7\linewidth}{!}{%
    \includegraphics{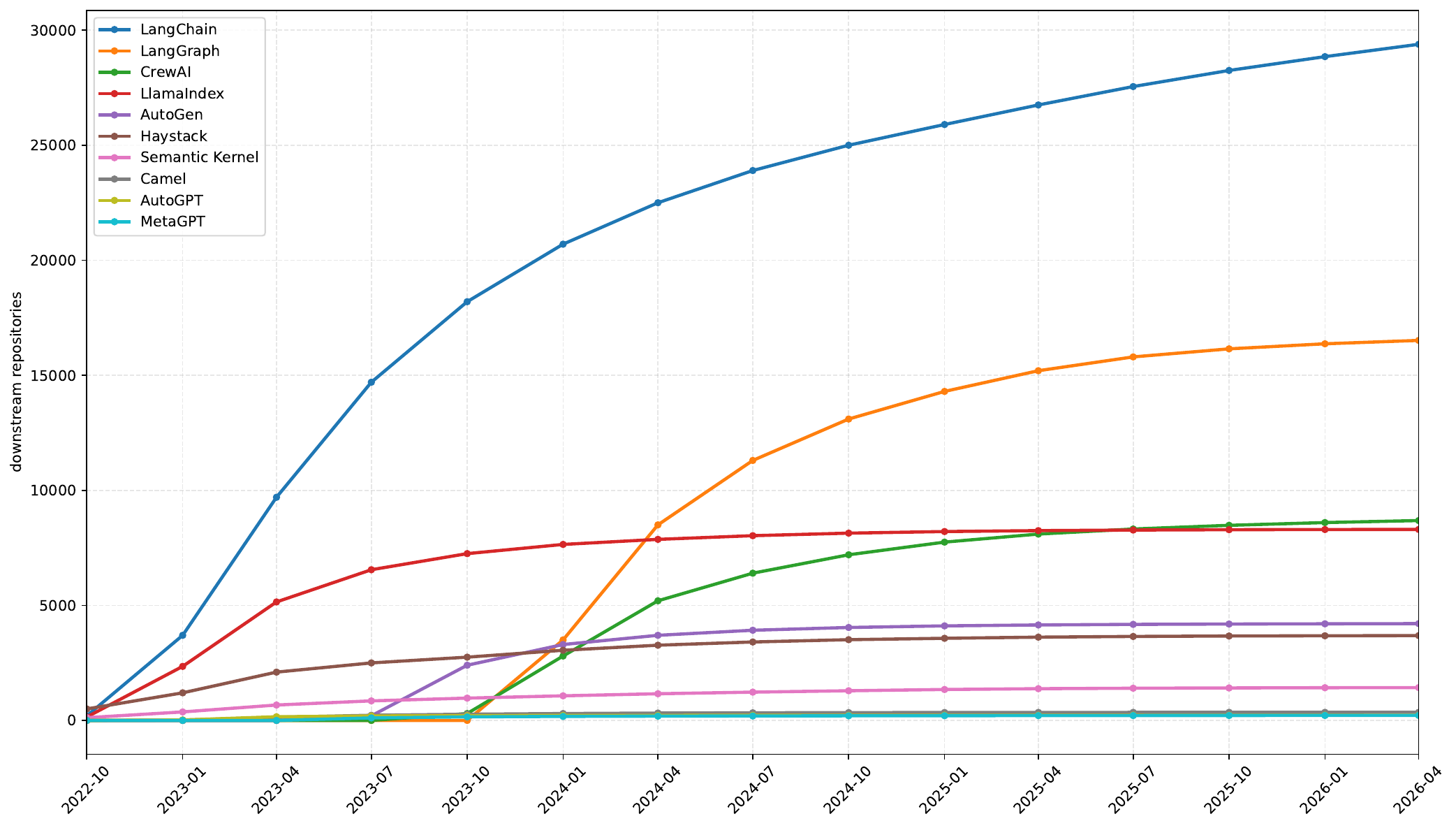}
    }
    \caption{Temporal Growth of Downstream Projects across Popular Agent Frameworks.}
    \label{fig:lifecycle}
\end{figure}

We analyzed the lifecycle status and temporal growth of downstream projects built on popular agent frameworks. Specifically, we characterize downstream repositories by lifecycle status and examine their temporal accumulation across frameworks. \autoref{tab:lifecycle_dist} presents the lifecycle-status distribution of downstream repositories, showing that LangGraph has the strongest retention signal, with 32.85\% of its downstream repositories updated within the last six months, while Haystack and AutoGPT have relatively high archived or dead proportions. \autoref{fig:lifecycle} further illustrates the temporal accumulation of downstream projects across frameworks, complementing the lifecycle-status view with a growth perspective. These results indicate that downstream ecosystem size should be considered together with maintenance retention when assessing the long-term sustainability of agent frameworks.

\begin{table}[width=.9\linewidth,cols=5,pos=!htbp]
\caption{Downstream Project Lifecycle Distribution by Popular Agent Framework.}
\label{tab:lifecycle_dist}

\begin{tabular*}{\tblwidth}{@{} LCCCC@{}}
\toprule
\textbf{Framework} &
\textbf{Active (\%)} &
\textbf{Intermittent (\%)} &
\textbf{Dormant (\%)} &
\textbf{Archived / Dead (\%)} \\
\midrule
AutoGen         & 5.93 & 12.55 & 47.89 & 33.63 \\
AutoGPT         & 2.73 & 9.09  & 15.45 & 72.73 \\
CrewAI          & 4.08 & 14.20 & 44.12 & 37.59 \\
LangGraph       & 6.37 & 26.48 & 50.39 & 16.76 \\
Haystack        & 5.03 & 6.69  & 11.55 & 76.74 \\
CAMEL           & 7.10 & 16.57 & 43.20 & 33.14 \\
LangChain       & 5.16 & 15.61 & 37.51 & 41.72 \\
LlamaIndex      & 4.48 & 11.71 & 28.54 & 55.26 \\
MetaGPT         & 4.33 & 12.02 & 28.85 & 54.81 \\
Semantic Kernel & 6.52 & 18.06 & 45.09 & 30.32 \\
\bottomrule
\end{tabular*}

\end{table}

\subsection{RQ2: Best Practices for Building Autonomous Agents}

\subsubsection{Derivation of Agent-Construction Best Practices}

\noindent \textbf{Motivation and Evidence Sources.} We derive agent-construction best practices because existing agent frameworks expose many reusable abstractions, but their guidance is fragmented across documentation, APIs, examples, source code, and external engineering guidelines. Without synthesizing these practices, it is difficult to systematically compare framework support or analyze code smells in downstream projects. To build this practice set, we collected evidence from three complementary sources: official documentation and tutorials of popular agent frameworks, framework API references and source-level implementations, and public engineering or security guidance from authoritative sources such as OWASP and OpenAI. We retained only recommendations that concern LLM agent construction or operation, are not tied to a single vendor product, and can be assessed through framework documentation, APIs, examples, source-level mechanisms, or observable downstream implementation evidence.

\noindent \textbf{Coding and Selection Process.} We have two researchers independently conduct open coding over the in-scope evidence to extract candidate practices related to core agent-construction concerns, including model selection, planning, memory management, agent description, tool design, tool description, runtime control, state management, credential management, and monitoring. We then merged semantically similar candidates through axial coding; for example, recommendations about tool schema, parameter annotation, and input/output clarification were grouped under tool-description practices. A practice was retained if it appeared in at least two independent evidence categories or was explicitly emphasized by an authoritative engineering, security, or reliability guideline and was directly applicable to agent construction. The two researchers agreed on 78.5\% of their independent ratings of candidate practices in the first round. After they discussed the disagreements, agreement rose to 92.8\%. A third researcher reviewed the remaining disagreements, and all three reached consensus on the final set of fourteen best practices.

\noindent \textbf{Practice Scope and Operationalization.} The resulting practices capture recurring engineering concerns rather than a strictly mutually exclusive taxonomy. We distinguish related practices by their primary concern, unit of analysis, and observable implementation signal; for example, tool design concerns the structure and boundaries of tool sets, while tool description concerns the semantic specification of individual tools. \autoref{tab:bp_derivation_summary} summarizes each practice, its evidence sources, whether it can be compared at the framework level, and whether it can be operationalized into downstream code smell patterns in RQ3. We also release the synthesized practices as a companion guideline repository.

\begin{table}[t]
\centering
\caption{Derivation and Operationalization of Agent-Construction Best Practices.}
\label{tab:bp_derivation_summary}
\small
\setlength{\tabcolsep}{4pt}
\renewcommand{\arraystretch}{1.12}
\resizebox{0.8\linewidth}{!}{%
\begin{threeparttable}
\begin{tabularx}{\textwidth}{
@{}l
>{\raggedright\arraybackslash}X
ccc
cc@{}}
\toprule
\textbf{ID} & \textbf{Best Practice} 
& \textbf{Doc} & \textbf{API} & \textbf{Guide}
& \makecell{\textbf{Comparison of}\\\textbf{Framework Support}}
& \makecell{\textbf{Downstream}\\\textbf{Code Smells}} \\
\midrule
BP1  & Manage memory according to task requirements
& \checkmark & \checkmark & \checkmark & \checkmark & \checkmark \\

BP2  & Provide clear agent descriptions
& \checkmark & \checkmark & \checkmark & \checkmark & \checkmark \\

BP3  & Equip agents with basic self-recovery capabilities
& \checkmark & \checkmark & \checkmark & \checkmark & \checkmark \\

BP4  & Keep tools atomic and limit the number of tools exposed to a single agent
& \checkmark & \checkmark & \checkmark & $\times$ & \checkmark \\

BP5  & Use concise and explicit tool descriptions
& \checkmark & \checkmark & \checkmark & $\times$ & \checkmark \\

BP6  & Manage credentials through secure external configuration
& \checkmark & \checkmark & \checkmark & $\times$ & \checkmark \\

BP7  & Incorporate explicit monitoring mechanisms into LLM agents
& \checkmark & \checkmark & \checkmark & \checkmark & \checkmark \\

BP8  & Adopt consistent tool naming conventions
& \checkmark & \checkmark & \checkmark & $\times$ & $\times$ \\

BP9  & Design explicit and layered state management
& \checkmark & \checkmark & \checkmark & $\times$ & $\times$ \\

BP10 & Avoid over-engineering and keep LLM agents as simple as task requirements allow
& \checkmark & $\times$ & \checkmark & $\times$ & $\times$ \\

BP11 & Use LLMs only where model-based judgment is genuinely needed
& \checkmark & $\times$ & \checkmark & $\times$ & $\times$ \\

BP12 & Decompose complex tasks into smaller, manageable, and atomic steps
& \checkmark & \checkmark & \checkmark & $\times$ & $\times$ \\

BP13 & Select models according to task requirements
& \checkmark & \checkmark & \checkmark & \checkmark & $\times$ \\
BP14 & Start from planning before implementation
& \checkmark & \checkmark & \checkmark & \checkmark & $\times$ \\
\bottomrule
\end{tabularx}
\begin{tablenotes}[para,flushleft]
\footnotesize
\item \textbf{Doc}: official documentation and tutorials; 
\textbf{API}: API references and source-level implementations; 
\textbf{Guide}: public engineering, security, or reliability guidance. 
\end{tablenotes}
\end{threeparttable}%
}
\end{table}

\subsubsection{Best Practices Summary} 

\paragraph{Best Practice 1: Manage memory according to task requirements.}
Agent memory should be designed around the information required by the target task, such as recent interaction history, compressed long-running context, past experience, domain knowledge, or reusable procedures~\cite{aiagentbestpracticesdevelopment}~\cite{claudecodebestpractices}. We compare memory support across five documentation-derived dimensions: sliding-window buffering, context truncation, episodic memory, semantic memory, and procedural memory. As shown in \autoref{tab:memory_capabilities_transposed}, all ten frameworks provide some form of recent conversational context, which explains the universal support for sliding-window memory. However, support becomes less uniform when memory requires explicit context control or long-term reuse. For context truncation, several frameworks provide first-class mechanisms, while others offer only moderate, indirect, or no documented support. LangChain and LangGraph are the only frameworks that provide extensive support across all five dimensions. Semantic memory is the most broadly supported long-term memory capability, with most frameworks providing retrieval, vector memory, knowledge stores, or fact-extraction mechanisms. In contrast, episodic and procedural memory are less consistently supported: extensive episodic-memory support is limited to a small number of frameworks, and extensive procedural-memory support is mainly provided by LangChain and LangGraph.

\begin{table}[t]
\centering
\caption{Framework Support for Memory Capabilities in Popular Agent Frameworks. Note that \Circle~indicates no documented mechanism for the memory capability; \LEFTcircle~indicates indirect support through prompts, storage, or custom state; \RIGHTcircle~indicates documented but scenario-limited native memory support; and \CIRCLE~indicates first-class documented memory APIs, abstractions, or examples.}
\label{tab:memory_capabilities_transposed}
\resizebox{0.8\linewidth}{!}{
\begin{threeparttable}
\begin{tabular}{l ccccc}
    \toprule[1.2pt]
    \textbf{Framework} & \textbf{Sliding} & \textbf{Truncation\tnote{1}} & \textbf{Episodic} & \textbf{Semantic} & \textbf{Procedural} \\
    \midrule
    LangChain & \CIRCLE & \CIRCLE & \CIRCLE & \CIRCLE & \CIRCLE \\
    LlamaIndex & \CIRCLE & \CIRCLE & \RIGHTcircle & \CIRCLE & \LEFTcircle \\
    Haystack & \CIRCLE & \Circle & \RIGHTcircle & \CIRCLE & \Circle \\
    AutoGen & \CIRCLE & \CIRCLE & \RIGHTcircle & \CIRCLE & \RIGHTcircle \\
    CrewAI & \CIRCLE & \CIRCLE & \CIRCLE & \CIRCLE & \RIGHTcircle \\
    MetaGPT & \CIRCLE & \LEFTcircle & \RIGHTcircle & \LEFTcircle & \LEFTcircle \\
    AutoGPT & \CIRCLE & \Circle & \Circle & \Circle & \Circle \\
    CAMEL & \CIRCLE & \RIGHTcircle & \RIGHTcircle & \CIRCLE & \LEFTcircle \\
    LangGraph & \CIRCLE & \CIRCLE & \CIRCLE & \CIRCLE & \CIRCLE \\
    Semantic Kernel & \CIRCLE & \CIRCLE & \LEFTcircle & \CIRCLE & \LEFTcircle \\
    \bottomrule[1.2pt]
\end{tabular}
\begin{tablenotes}[para,flushleft]
    \footnotesize
    \item[1] Refers to mechanisms for controlling context growth under limited LLM context windows, including summarization, compression, trimming, and deletion.
\end{tablenotes}
\end{threeparttable}
}
\end{table}

\paragraph{Best Practice 2: Provide clear agent description.}

\begin{table}[t]
\centering
\caption{Framework Support for Agent Description in Popular Agent Frameworks.}
\label{tab:agent_description_support}
\setlength{\tabcolsep}{5pt}
\resizebox{0.8\linewidth}{!}{
\begin{threeparttable}
\begin{tabular}{l c c p{6cm}}
\toprule
\textbf{Framework} & \textbf{System Prompt} & \textbf{Structured Fields} & \textbf{Description Fields} \\
\midrule
LangChain        & \checkmark & Weak     & System\_Prompt \\
LangGraph        & \checkmark & Moderate & Prompt; Graph/State-Based Definition \\
CrewAI           & \checkmark & Strong   & Role, Goal, Backstory \\
AutoGen          & \checkmark & Moderate & Description, System\_Message \\
LlamaIndex       & \checkmark & Weak     & System\_Prompt \\
Haystack         & \checkmark & Moderate & System\_Prompt, Exit\_Conditions \\
Semantic Kernel  & \checkmark & Strong   & Description, Instructions \\
MetaGPT          & \checkmark & Strong   & Profile, Goal, Constraints \\
CAMEL            & \checkmark & Moderate & System Message, Task\_Prompt, Task\_Type \\
AutoGPT          & \checkmark & Weak     & System\_Prompt \\
\bottomrule
\end{tabular}
\end{threeparttable}
}
\end{table}

A clear agent description should specify the agent's role, objective, context, and behavioral constraints so that its intended function is explicit and stable during coordination, delegation, and evaluation~\cite{aiagentbestpracticesdevelopment}~\cite{claudecodebestpractices}~\cite{githubcopilotcloudagentbestpractices}. \autoref{tab:agent_description_support} compares framework support through system prompts, structured fields beyond plain prompts, and explicitly exposed descriptive components. It shows that CrewAI, Semantic Kernel, and MetaGPT provide the strongest support for structured descriptions through fields such as role, goal, profile, description, instructions, or constraints. LangGraph, AutoGen, Haystack, and CAMEL provide moderate structure through graph/state definitions, descriptions, exit conditions, task prompts, or task types. LangChain, LlamaIndex, and AutoGPT rely more heavily on prompt-centric definitions.

\begin{table*}[t]
\centering
\caption{Framework Support for Runtime-Resilience Mechanisms in Popular Agent Frameworks. Note that \Circle~indicates no documented recovery mechanism; \LEFTcircle~indicates indirect support through generic configuration, custom handling, or adjacent state APIs; \RIGHTcircle~indicates documented but scenario-limited recovery support; and \CIRCLE~indicates first-class documented APIs, abstractions, or examples for iteration, retry, termination, or checkpointing.}
\label{tab:self_recovery_support}
\resizebox{0.8\linewidth}{!}{
\begin{threeparttable}
\begin{tabular}{lcccc}
\toprule
\textbf{Framework} & \textbf{Iteration} & \textbf{Retry} & \textbf{Termination Control} & \textbf{Checkpoint} \\
\midrule
LangChain        & \CIRCLE & \CIRCLE      & \CIRCLE      & \CIRCLE \\
LangGraph        & \CIRCLE & \CIRCLE      & \CIRCLE      & \CIRCLE \\
CrewAI           & \CIRCLE & \CIRCLE      & \RIGHTcircle & \CIRCLE \\
AutoGen          & \CIRCLE & \RIGHTcircle & \CIRCLE      & \RIGHTcircle \\
LlamaIndex       & \CIRCLE & \CIRCLE      & \CIRCLE      & \RIGHTcircle \\
Haystack         & \CIRCLE & \RIGHTcircle & \CIRCLE      & \CIRCLE \\
Semantic Kernel  & \CIRCLE & \Circle      & \CIRCLE      & \CIRCLE \\
MetaGPT          & \CIRCLE & \Circle      & \RIGHTcircle & \CIRCLE \\
CAMEL            & \CIRCLE & \RIGHTcircle & \CIRCLE      & \LEFTcircle \\
AutoGPT          & \LEFTcircle & \LEFTcircle   & \LEFTcircle      & \LEFTcircle \\
\bottomrule
\end{tabular}
\end{threeparttable}
}
\end{table*}

\paragraph{Best Practice 3: Equip agents with basic self-recovery capabilities.}
Autonomous agents can loop, stall, issue invalid tool calls, or be interrupted during multi-step execution~\cite{cigen_azure_ai_agents}~\cite{claudecodebestpractices}. We therefore evaluate framework support for runtime resilience through four mechanisms: iteration bounds, retry handling, termination control, and checkpointing. As shown in \autoref{tab:self_recovery_support}, LangChain and LangGraph provide the broadest documented support, with first-class middleware, retry policies, termination controls, and checkpoint-based persistence. Other frameworks expose these capabilities more unevenly.  Overall, execution bounding is the most common recovery mechanism, while retry and checkpointing remain less uniformly supported across frameworks.

\paragraph{Best Practice 4: Keep tools atomic and limit the number of tools exposed to a single agent.}
Tools should be designed as task-aligned execution units with clear functional boundaries, and each agent should be exposed only to the tools required by its current role or task~\cite{owaspaiagentsecurity,composioaitoolsfieldguide}. Overly broad tools make tool behavior difficult to reason about, while overly large tool sets increase context overhead and make it harder for the model to select the correct action. Existing engineering guidance therefore recommends granting agents the minimum necessary tools, decomposing tools around natural task boundaries, and avoiding unnecessary tool definitions in the model context. In agent construction, this means separating tools for knowledge retrieval, computation, external actions, and AI-service calls when they serve different execution intents, while avoiding multiple tools with overlapping functions.

\paragraph{Best Practice 5: Use concise and explicit tool descriptions.}
Tool descriptions should be written as compact operational specifications rather than informal comments. For each tool, developers should clearly state what the tool does, when the agent should invoke it, what inputs or identifiers are required, what output the tool returns, and any important constraints such as confirmation before side effects, valid input formats, parameter dependencies, or output limits~\cite{cigen_azure_ai_agents}~\cite{aiagentbestpracticesdevelopment}~\cite{composioaitoolsfieldguide}. This is especially important because the model selects and parameterizes tools from the metadata exposed in the tool interface, rather than from the hidden implementation. Vague, overly long, or incomplete descriptions can therefore lead to incorrect tool selection, invalid arguments, unsafe actions, or unnecessary clarification turns.

\paragraph{Best Practice 6: Manage credentials through secure external configuration.}
Credentials such as API keys, access tokens, and secret identifiers should be supplied through environment variables, secret managers, or other controlled configuration channels rather than embedded in source code~\cite{cursoragentbestpractices}. This is especially important for open-source and collaborative agent projects, where leaked credentials can be reused or abused. Among the examined frameworks, AutoGen, CrewAI, and Haystack make this practice relatively explicit through environment-variable, .env, or secret-management guidance, while most other frameworks support externalized configuration but present it mainly as a setup convention rather than a security requirement.

\paragraph{Best Practice 7: Incorporate explicit monitoring mechanisms into LLM agents.}
LLM agents should expose runtime signals such as execution status, tool interactions, and failure conditions, because multi-step reasoning and external tool use make failures difficult to diagnose without observability~\cite{owaspaiagentsecurity}~\cite{cigen_azure_ai_agents}~\cite{aiagentbestpracticesdeployment}~\cite{composioaitoolsfieldguide}. We compare framework monitoring support from three perspectives: built-in parameters or hooks, officially documented external monitoring APIs or integrations, and native monitoring platforms. As shown in \autoref{tab:framework_monitoring_support}, LangChain, LangGraph, LlamaIndex, and CrewAI provide support across all three categories, while AutoGen, Haystack, Semantic Kernel, and CAMEL support built-in monitoring mechanisms and external integrations but do not provide native monitoring platforms. MetaGPT and AutoGPT mainly rely on external monitoring integrations rather than framework-level monitoring parameters or native platforms.

\begin{table*}[t]
\centering
\caption{Framework Support for Monitoring Mechanisms in Popular Agent Frameworks.}
\label{tab:framework_monitoring_support}
\resizebox{0.8\linewidth}{!}{
\begin{threeparttable}
\begin{tabular}{lccc}
\toprule
\textbf{Framework} & \textbf{Built-in Param.} & \textbf{External API} & \textbf{Native Platform} \\
\midrule
LangChain        & \checkmark & \checkmark & \checkmark \\
LangGraph        & \checkmark & \checkmark & \checkmark \\
LlamaIndex       & \checkmark & \checkmark & \checkmark \\
CrewAI           & \checkmark & \checkmark & \checkmark \\
AutoGen          & \checkmark & \checkmark & $\times$ \\
Haystack         & \checkmark & \checkmark & $\times$ \\
Semantic Kernel  & \checkmark & \checkmark & $\times$ \\
CAMEL            & \checkmark & \checkmark & $\times$ \\
MetaGPT          & $\times$   & \checkmark & $\times$ \\
AutoGPT          & $\times$   & \checkmark & $\times$ \\
\bottomrule
\end{tabular}
\end{threeparttable}
}
\end{table*}

\paragraph{Best Practice 8: Adopt consistent tool naming conventions.}
Tool names should be short, descriptive, and consistent in formatting, separators, and casing, because the model uses names together with descriptions to distinguish candidate actions~\cite{composioaitoolsfieldguide}. Although most frameworks expose tool names directly or derive them from functions and classes, explicit naming guidance is generally weaker than other tool-definition support. Haystack provides a clearer baseline by deriving predictable names from function names or snake\_case component class names, but most ecosystems leave naming conventions largely to developers.

\paragraph{Best Practice 9: Design explicit and layered state management.}
State should be treated as a structured execution context rather than an unbounded message history, covering information such as task goals, current plans, progress, tool results, pending actions, errors, and approval signals. Poor state management can cause repeated actions, polluted context, failed recovery, and information loss during multi-agent handoff~\cite{claudecodebestpractices}. Effective designs therefore separate current execution state, session-level state, and cross-session long-term memory, with explicit boundaries, persistence rules, and recovery semantics.

\paragraph{Best Practice 10: Avoid over-engineering and keep LLM agents as simple as task requirements allow.}
LLM agents should use only the complexity required by the task, avoiding speculative abstractions, premature extensibility, unused configurability, or elaborate logic for unlikely cases~\cite{claudecodebestpractices}. Because LLM agents already combine prompts, tools, memory, planning, and runtime control, unnecessary layers can obscure execution flow and enlarge the defect surface. Developers should therefore favor direct, task-oriented implementations and add abstraction or defensive logic only when there is clear evidence that it is needed.

\paragraph{Best Practice 11: Use LLMs only where model-based judgment is genuinely needed.}
LLMs should be used only for steps that require semantic interpretation, open-ended reasoning, language generation, or synthesis over incomplete context~\cite{cigen_azure_ai_agents}. Deterministic tasks such as routing, validation, state updates, formatting, retry triggering, and termination checks can often be implemented more reliably in code. A well-designed LLM agent should therefore separate model-driven decisions from explicit program logic to reduce unnecessary uncertainty, latency, cost, and reproducibility risk.

\paragraph{Best Practice 12: Decompose complex tasks into smaller, manageable, and atomic steps.}
Complex tasks should be decomposed into smaller, atomic steps rather than handled as a single broad objective~\cite{openaibuildingagentsguide}. Decomposition is especially useful for long-horizon workflows involving planning, tool use, memory access, or interaction with external systems, because it clarifies responsibilities, constrains local decisions, supports intermediate validation, and makes failures easier to recover from. LLM agents should therefore avoid monolithic prompts when tasks can be separated into explicit subtasks with clearer boundaries.

\paragraph{Best Practice 13: Select models according to task requirements.}
Model selection should match task requirements such as reasoning ability, tool-calling reliability, multimodal support, latency, cost, deployment flexibility, and acceptable failure modes~\cite{openaibuildingagentsguide}. Effective frameworks therefore benefit from flexible access to heterogeneous model ecosystems through both direct provider integrations and gateway-style integrations. As shown in \autoref{tab:model_support_trichotomy}, LlamaIndex provides the broadest documented model-access coverage, followed by LangChain/LangGraph and CAMEL. Haystack and CrewAI also expose moderate integration breadth, while MetaGPT provides a relatively balanced set of direct-provider and gateway integrations. Semantic Kernel, AutoGen, and AutoGPT expose smaller and more curated model-access surfaces. Overall, gateway and compatibility integrations often outnumber direct provider integrations, indicating that many frameworks support model selection through routers, OpenAI-compatible endpoints, hosted inference platforms, and local serving runtimes in addition to native provider SDKs.
\begin{table}[t]
\centering
\caption{Framework Support for Model Providers and Gateways in Popular Agent Frameworks.}
\label{tab:model_support_trichotomy}
\resizebox{0.8\linewidth}{!}{
\begin{threeparttable}
\begin{tabular}{l c c}
\toprule
\textbf{Framework} & \textbf{Provider (e.g., OpenAI, Anthropic)} & \textbf{Gateway (e.g., LiteLLM)} \\
\midrule
LangChain/LangGraph & 17 & 34 \\
LlamaIndex & 21 & 57 \\
CAMEL & 15 & 30 \\
Haystack & 9 & 16 \\
CrewAI & 8 & 14 \\
MetaGPT & 11 & 10 \\
Semantic Kernel & 5 & 7 \\
AutoGen & 5 & 4 \\
AutoGPT & 4 & 4 \\
\bottomrule
\end{tabular}
\end{threeparttable}
}
\end{table}

\paragraph{Best Practice 14: Start from planning before implementation.}
Agent construction should begin with explicit planning, where the task is clarified, decomposed into subgoals, constrained by dependencies, and organized into an expected action path before tool use, code generation, or multi-agent orchestration begins~\cite{openaibuildingagentsguide}~\cite{claudecodebestpractices}~\cite{cursoragentbestpractices}. We compare planning support through multi-agent coordination, plan-and-execute mechanisms, ReAct-style loops, reflection or critique loops, and human-in-the-loop control. As shown in \autoref{tab:planning_support}, multi-agent coordination, plan-and-execute support, and human-in-the-loop control are widely documented across popular frameworks. In contrast, ReAct-style loops and explicit reflection or critique mechanisms are supported by a smaller subset of frameworks.

\begin{table}[t]
\centering
\caption{Planning Support in Popular Agent Frameworks.}
\label{tab:planning_support}
\resizebox{0.8\linewidth}{!}{
\begin{threeparttable}
\begin{tabular}{l c c c c c}
\toprule
\textbf{Framework} & \textbf{Multi-Agent} & \textbf{Plan-and-Execute} & \textbf{ReAct} & \textbf{Reflection} & \textbf{Human-in-the-Loop}\\
\midrule
LangChain        & \checkmark & \checkmark & \checkmark & \checkmark & \checkmark \\
LangGraph        & \checkmark & \checkmark & \checkmark & \checkmark & \checkmark \\
CrewAI           & \checkmark & \checkmark & $\times$ & \checkmark & \checkmark \\
LlamaIndex       & \checkmark & \checkmark & \checkmark & \checkmark & \checkmark \\
AutoGen          & \checkmark & \checkmark & \checkmark & \checkmark & \checkmark \\
Haystack         & $\times$ & $\times$ & $\times$ & $\times$ & \checkmark \\
Semantic Kernel  & \checkmark & \checkmark & $\times$ & $\times$ & \checkmark \\
MetaGPT          & \checkmark & \checkmark & \checkmark & $\times$ & $\times$ \\
CAMEL            & \checkmark & \checkmark & $\times$ & $\times$ & \checkmark \\
AutoGPT          & $\times$ & $\times$ & $\times$ & $\times$ & $\times$ \\
\bottomrule
\end{tabular}
\end{threeparttable}
}
\end{table}

\subsubsection{Cross-Framework Summary of Best-Practice Support}

\noindent \textbf{Comparable Practices.} To provide an integrated view of the results above, we aggregate framework support for six best practices with explicit framework-level comparison dimensions: memory management, agent description, self-recovery, monitoring, model selection, and planning. These practices are selected because they expose observable mechanisms such as documented APIs, configuration parameters, built-in abstractions, official examples, monitoring integrations, or model-access interfaces.

\noindent \textbf{Scoring Rubric.} We use a four-level rubric to characterize framework support:  0 for no framework support, 1 for basic or indirect support, 2 for partial native support, and 3 for strong native support. The score captures how readily a framework makes a practice available to developers, rather than whether the practice is theoretically possible to implement through custom code. Two researchers independently scored each framework on each practice included in the comparison. Their scores agreed in 85\% of cases in the first round and in 96.7\% after they discussed their differences. A third researcher reviewed the remaining disagreements, and all three researchers agreed on the final scores.

\begin{figure}[pos=!htbp]
    \centering
    \resizebox{0.6\linewidth}{!}{%
    \includegraphics{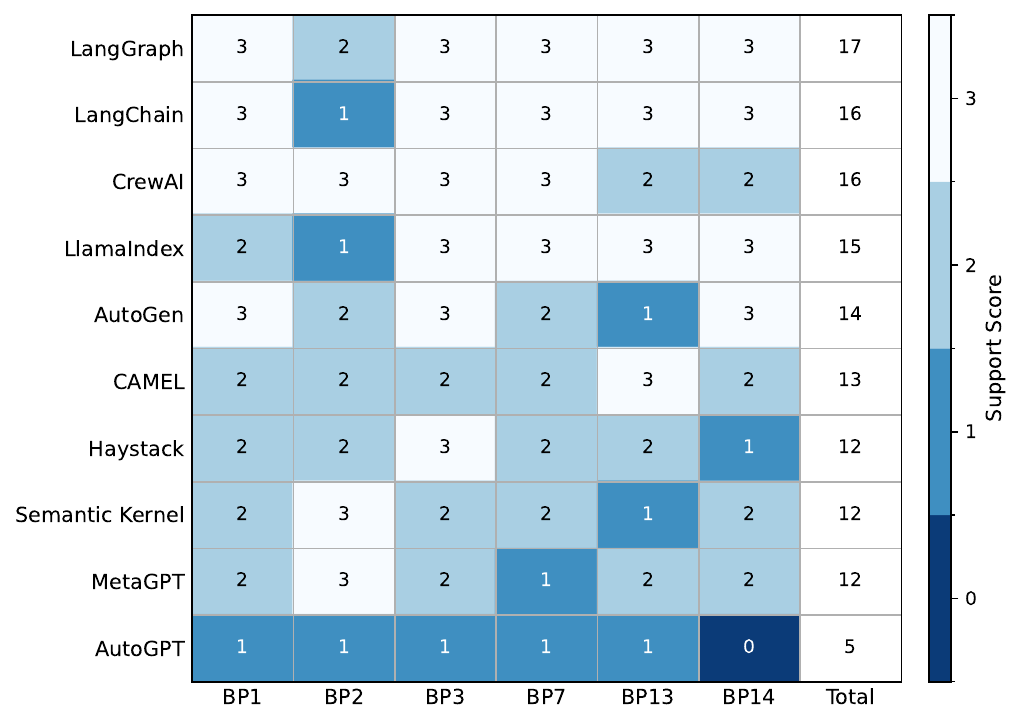}
    }
\caption{Cross-Framework Support for Comparable Best Practices.}
    \label{fig:bp_support_heatmap_matrix}
\end{figure}

\noindent \textbf{Summary Results.} \autoref{fig:bp_support_heatmap_matrix} presents the scoring matrix and aggregate scores. LangGraph achieves the highest aggregate score, followed closely by LangChain and CrewAI, indicating the strongest overall support for the comparable construction practices. LlamaIndex and AutoGen also provide broad support, but with weaker agent-description or model-access scores. CAMEL, Haystack, Semantic Kernel, and MetaGPT show more uneven coverage across practices, while AutoGPT provides the narrowest documented support. Overall, mainstream frameworks differ not only in individual capabilities but also in the balance of support across memory, description, runtime resilience, monitoring, model access, and planning.

\subsection{RQ3: Analysis of Common Code Smells in Agent Projects}
\label{sec:rq3}
\noindent \textbf{Stratified Sampling Strategy.} To answer RQ3, we analyze code smells using a stratified sampling design applied to the downstream repository corpus described in \autoref{sec:dataset_construction}. The full corpus contains 73,014 repositories that depend on the ten popular agent frameworks and is used for the ecosystem-level analyses in RQ1. For RQ3, however, several code smell detectors require source-level extraction, framework-specific usage analysis, and semantic validation, making exhaustive manual validation of the full corpus impractical. In addition, downstream adoption is highly skewed across frameworks, with a small number of frameworks accounting for most repositories. To balance scalability and ecosystem representativeness, we adopt a sampling design stratified by framework, with proportional allocation and a minimum effective sample size. Specifically, each framework-specific downstream ecosystem contributes an effective stratum sample size corresponding to 20\% of its repositories, while frameworks with smaller ecosystems are assigned a minimum effective stratum sample size of 200 projects. The reporting target of 20\% corresponds to approximately one in five repositories for seven frameworks. The minimum of 200 increases this fraction to 56.66\% for CAMEL (200 of 353), 87.72\% for AutoGPT (200 of 228), and 91.74\% for MetaGPT (200 of 218). The ratios of ecosystem size to reporting target are therefore approximately 5 for the seven larger ecosystems and 1.765, 1.140, and 1.090 for CAMEL, AutoGPT, and MetaGPT, respectively.

\begin{table}[H]
\centering
\caption{Operationalization of Code Smells in Downstream Agent Projects.}
\label{tab:defect_operationalization}
\small
\setlength{\tabcolsep}{4pt}
\renewcommand{\arraystretch}{1.15}
\resizebox{0.8\linewidth}{!}{%
\begin{threeparttable}
\begin{tabularx}{\textwidth}{
@{}l
>{\raggedright\arraybackslash}X
>{\centering\arraybackslash}p{0.10\textwidth}
>{\centering\arraybackslash}p{0.20\textwidth}
>{\centering\arraybackslash}p{0.13\textwidth}
>{\centering\arraybackslash}p{0.13\textwidth}@{}}
\toprule
\textbf{ID} & \textbf{Code Smell}
& \textbf{Related Practice} & \textbf{Signal} & \textbf{Method} & \textbf{Validation} \\
\midrule
S1 & Information-loss memory strategy
& BP1
& Trim/delete without summary
& Static
& Rule \\

S2 & Incomplete agent description
& BP2
& Missing components
& Static + LLM
& Human \\

S3 & Semantic conflict in agent description
& BP2
& Inconsistent semantics
& Static + LLM
& Human \\

S4 & Missing self-recovery mechanisms
& BP3
& No retry/termination/checkpoint
& Static
& Rule \\

S5 & Excessive tools per agent
& BP4
& $\geq$20 tools
& Static
& Threshold \\

S6 & Functional overlap among tools
& BP4
& Overlapping tool functions
& Static + LLM
& Human \\

S7 & Missing tool I/O specification
& BP5
& No explicit input/output
& Static + LLM
& Human \\

S8 & Overly verbose tool description
& BP5
& $>$600 characters
& Static
& Threshold \\

S9 & Hard-coded credentials
& BP6
& Secret-like strings
& Static
& Manual \\

S10 & Missing monitoring mechanism
& BP7
& No tracing/logging/monitoring
& Static
& Rule \\
\bottomrule
\end{tabularx}
\begin{tablenotes}[para,flushleft]
\footnotesize
\item \textbf{Static}: rule-based analysis over source files, framework API usages, configuration patterns, or secret-like strings.
\textbf{Static + LLM}: static extraction followed by GPT-5.5-assisted semantic judgment.
\textbf{Human}: validation against human consensus labels.
\textbf{Rule}: deterministic matching.
\textbf{Threshold}: predefined threshold-based detection.
\textbf{Manual}: manual confirmation after static detection.
\end{tablenotes}
\end{threeparttable}%
}
\end{table}

\noindent \textbf{Scope of Code Smells.} Based on the RQ3 reporting set, we investigate how violations of selected best practices manifest as code smells in downstream agent implementations. In this paper, we use the term \emph{code smell} to refer to an observable violation of an agent-construction best practice that may weaken the robustness, maintainability, security, observability, or controllability of LLM agents. Although RQ2 identifies a broader set of best practices, not all of them can be reliably detected at the repository level. Some practices primarily concern high-level architectural decisions, framework-side design choices, or broader engineering preferences, and therefore do not expose consistent implementation signals in source code. Accordingly, RQ3 focuses on the subset of best practices whose violations can be explicitly operationalized through observable repository-level indicators.

\noindent \textbf{Repository Filtering.} Before applying the detectors, we filter repository files to focus on implementation code that is likely to reflect downstream agent-construction decisions. We exclude test code, documentation, examples, demos, tutorials, notebooks, generated or built artifacts, vendor and third-party code, fixtures, mocks, stubs, fake or dummy implementations, templates, scaffolds, deprecated code, archived code, and legacy backups. Concretely, this filtering removes common directories and files such as \texttt{test/}, \texttt{tests/}, \texttt{\_\_tests\_\_/}, \texttt{docs/}, \texttt{examples/}, \texttt{demo/}, \texttt{notebooks/}, \texttt{generated/}, \texttt{dist/}, \texttt{build/}, \texttt{vendor/}, \texttt{third\_party/}, \texttt{fixtures/}, \texttt{mocks/}, \texttt{templates/}, \texttt{deprecated/}, and file-name patterns such as \texttt{test\_*.py}, \texttt{*\_test.py}, and generated-file markers such as ``Generated by'', ``Code generated'', ``DO NOT EDIT'', and ``Auto-generated''. These files are excluded because they often contain mock agents, synthetic credentials, placeholder tools, intentionally incomplete workflows, or copied library code, none of which reliably represent production agent construction. \autoref{tab:defect_operationalization} summarizes how these best practices are translated into code smells for downstream analysis. For each code smell, we define an observable detection signal, the analysis method used to identify it, and the corresponding validation strategy. Because several best practices are related at the conceptual level, we manually reviewed the mapping between best practices and definitions of code smells using a primary-concern rule.

\noindent \textbf{Static Detection.} We derive static detection rules by mapping each target mechanism to the implementation patterns documented in official framework guides and API references. Monitoring, for example, can be configured through built-in parameters, integrated through external APIs, or provided by a framework-native monitoring platform. To account for API evolution, we also examine available historical documentation, version-specific guides, and developer discussions, and consolidate the identified alternatives into mechanism-specific matching rules. We then apply abstract syntax tree (AST) analysis to locate these patterns in downstream source code. For custom abstractions, the rules cover forms supported by both current and earlier framework versions, such as tool decorators, built-in parameters, and imported definitions used to implement custom tools.

\begin{figure}[pos=!htbp]
    \centering
    \resizebox{0.8\linewidth}{!}{%
    \includegraphics{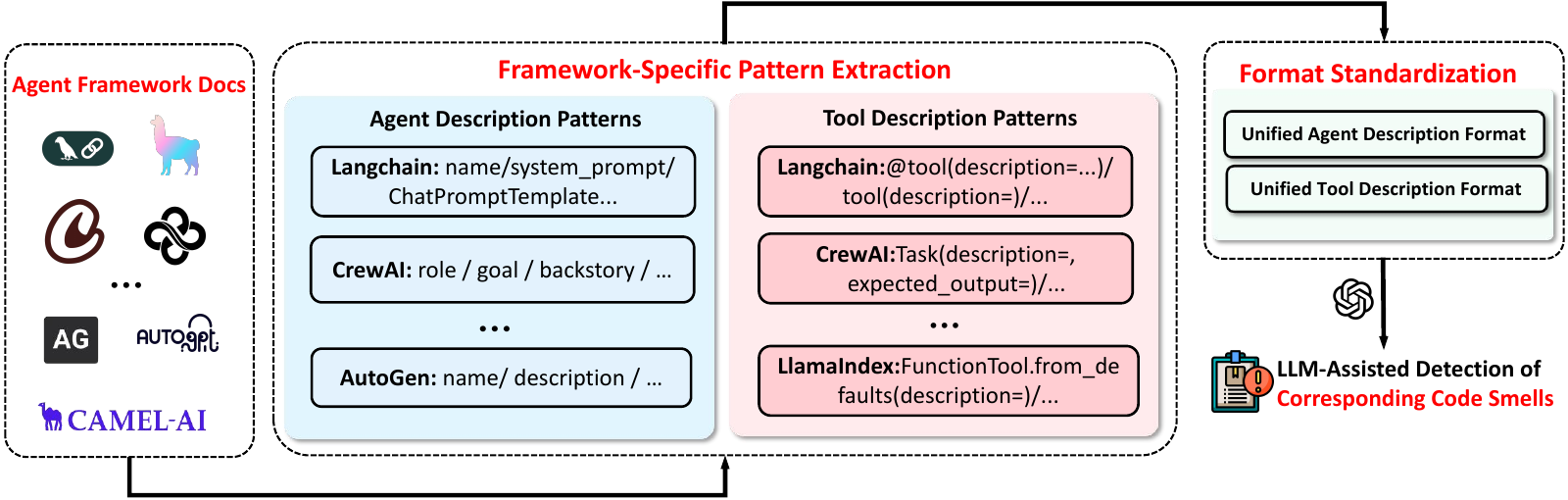}
    }
    \caption{Workflow of LLM-Assisted Semantic Detection of Code Smells.}
    \label{fig:llm_assisted_detection}
\end{figure}

\paragraph{LLM-assisted Semantic Analysis.}
\noindent \textbf{Detection Workflow.} Some criteria in our analysis require semantic judgment and therefore cannot be fully determined by rule-based static analysis alone. \autoref{fig:llm_assisted_detection} illustrates the workflow of our LLM-assisted semantic detection. We first extract framework-specific construction patterns from official framework documentation and APIs, normalize them into unified evidence formats, and submit them to GPT-5.5 for semantic judgment of code smells. Each query contains the unified definition of a code smell, the framework-normalized repository evidence, and a constrained JSON output schema. The model is instructed to judge only from the provided evidence and return both a binary label and a short rationale; invalid or unparsable outputs are re-queried once using the same prompt and configuration.

\noindent \textbf{Evidence Extraction and Repository-Level Aggregation.} To extract prompts, agent descriptions, and other natural-language evidence, we combine regular-expression matching with AST analysis and static resolution of referenced file paths. This process accommodates text defined within source code as well as separate assets such as \texttt{.txt} files. Because manual semantic assessment is labor-intensive and can involve subjective judgments, we use GPT-5.5 to support analysis at the scale of the dataset and compare its judgments with human annotations. For each code smell, the extracted evidence is organized by repository, and descriptions associated with multiple agents in the same repository are combined in the semantic-assessment input. A repository receives the corresponding label when evidence from at least one of its agents meets that code-smell criterion, and it contributes at most one count to each category.

\noindent \textbf{Human Validation.} We further assess reliability through independent human validation. We randomly sample 50 instances for each LLM-evaluated task: agent-description assessment in Best Practice 2, functional-overlap assessment for Code Smell 2 of Best Practice 4, and tool-I/O-specification assessment for Code Smell 1 of Best Practice 5. For Best Practice 2, two human annotators label six dimensions: goal, backstory, role, success criteria, example, and semantic alignment. The first-round raw agreement is 98\%, 100\%, 98\%, 96\%, 96\%, and 92\% for these six dimensions, respectively, 96\% for Best Practice 4 functional overlap, and 98\% for Best Practice 5 tool I/O specification. After resolving disagreements through discussion, GPT-5.5 agrees with the human consensus on 88\%, 90\%, 92\%, 94\%, 88\%, and 80\% of the six Best Practice 2 dimensions, respectively, as well as 84\% for functional overlap and 88\% for tool I/O specification. We therefore use GPT-5.5-assisted labels for large-scale semantic screening, while interpreting the resulting measurements as approximate prevalence estimates rather than exact ground truth.

\noindent \textbf{Audit of Custom Implementations.} Custom functionality may also be implemented outside the patterns covered by our static rules. To assess whether such implementations affect the RQ3 classifications, we conducted a separate repository-level audit of S1 (information-loss memory strategy), S4 (missing self-recovery mechanisms), and S10 (missing monitoring mechanism), whose associated mechanisms can be implemented through custom code. Within each framework ecosystem, we randomly selected 5\% of repositories, yielding 3,651 repositories for manual inspection. Two experts annotated these repositories independently, achieving an initial raw agreement of 94\%; two rounds of discussion resolved the disagreements. We compared their consensus annotations with the corresponding detection results. For the historical snapshots inspected, 96\% of audited repositories either contained no relevant custom implementation or contained a custom implementation that still met the operational criterion for the corresponding code smell.

\noindent \textbf{Denominators for the reported proportions.} S1 uses the 486 repositories with detected memory-management mechanisms. S2 and S3 use the 3,009 repositories with agent descriptions. S5, S7, and S8 use the 4,821 repositories with tool descriptions, while S6 uses the 633 repositories with multiple tools bound to the same agent or tool group. The aggregate proportions for S4, S9, and S10 use 13,002 projects after cross-framework deduplication.

\paragraph{Code Smell 1: Information-Loss Memory Strategy.}
This code smell captures memory-management implementations that reduce conversational context through trimming, deletion, or truncation without using summarization, which may discard task-relevant information. Based on the official memory APIs of popular frameworks, including LangChain, LangGraph, and Semantic Kernel, we identify repositories that adopt explicit memory-management mechanisms provided by these frameworks and further categorize them into three groups: only trim/delete/truncation-style reduction, summary-only mechanisms, and mixed strategies that combine summarization with lossy context reduction. As shown in \autoref{tab:downstream_memory_practices}, after deduplicating repositories across framework ecosystems, among repositories with detected popular-framework-provided memory-management mechanisms, 60.70\% rely only on trim/delete/truncation-style reduction, 19.55\% use summary-only mechanisms, and 19.75\% combine summarization with lossy reduction. These results indicate that downstream memory management based on popular framework-provided mechanisms more often relies on direct context reduction than semantics-preserving compression.

\begin{table}[t]
\centering
\caption{Detected Memory-Management Strategy Combinations in Downstream Agent Projects.}
\label{tab:downstream_memory_practices}
\resizebox{0.8\linewidth}{!}{
\begin{threeparttable}
\begin{tabular}{lcccc}
\toprule
\textbf{Framework} & \textbf{Projects} & \makecell{\textbf{Only Trim/Delete}} & \textbf{Only Summary} & \makecell{\textbf{Mixed with}\\\textbf{Summary}} \\
\midrule
LangChain        & 320 & 198 & 73 & 49 \\
LangGraph        & 173 & 105 & 19 & 49 \\
Semantic Kernel  & 7   & 5   & 2  & 0  \\
\midrule
Total\tnote{1}   & 486 & 295 & 95 & 96 \\
Percentage       & 100\% & 60.70\% & 19.55\% & 19.75\% \\
\bottomrule
\end{tabular}
\begin{tablenotes}[para,flushleft]
\footnotesize
\item[1] The Total row reports deduplicated repository counts rather than the direct sum of framework-level counts.
\end{tablenotes}
\end{threeparttable}
}
\end{table}

\find{\textbf{Finding 1:} Among downstream projects that adopt memory-management mechanisms provided by popular frameworks, 60.70\% rely only on trim/delete/truncation-style reduction without summarization.}

\paragraph{Code Smell 2: Incomplete Agent Description.}
This code smell refers to agent descriptions that omit key components needed to specify the agent's intended behavior. We assess whether extracted agent descriptions contain observable elements, including goal, backstory, success criteria, and examples. Following the official documentation and API usage patterns of the ten studied frameworks, we extract agent-description evidence only when description-related fields or prompts are statically bound to framework-recognized agent definitions. As shown in \autoref{tab:downstream_agent_description_components}, from the 15,042 reported framework-project observations, we identify agent-description evidence in 3,009 deduplicated repositories, covering 21,076 extracted agent-description records. Many reported projects do not expose such evidence because they either do not define agents using the official documentation patterns considered in our extraction rules, or they introduce the framework for other functions rather than explicit agent construction. Among repositories with identified agent descriptions, only 215 repositories contain all four description components, namely goal, backstory, success criteria, and example, accounting for 7.15\%. In contrast, 2,794 repositories, or 92.85\%, still miss at least one component.

\begin{table}[t]
\centering
\caption{Detected Agent-Description Components in Downstream Agent Projects.}
\label{tab:downstream_agent_description_components}
\resizebox{0.9\linewidth}{!}{%
\begin{threeparttable}
\begin{tabular}{lcccccc}
\toprule
\textbf{Framework} & \textbf{Projects} & \textbf{Goal} & \textbf{Backstory} & \textbf{Success Criteria} & \textbf{Example} & \textbf{Semantic Match} \\
\midrule
LangChain        & 460   & 364   & 335   & 188   & 44 & 458 \\
LangGraph        & 498   & 402   & 364   & 275   & 75 & 495 \\
CrewAI           & 1,219 & 1,181 & 1,153 & 260   & 37 & 1,216 \\
LlamaIndex       & 166   & 136   & 116   & 67    & 17 & 166 \\
AutoGen          & 596   & 448   & 415   & 362   & 83 & 594 \\
Haystack         & 20    & 16    & 14    & 9     & 1  & 19 \\
Semantic Kernel  & 88    & 76    & 72    & 64    & 18 & 88 \\
CAMEL            & 87    & 69    & 65    & 27    & 7  & 87 \\
AutoGPT          & 14    & 9     & 9     & 5     & 1  & 14 \\
MetaGPT          & 46    & 25    & 23    & 10    & 1  & 46 \\
\midrule
Total\tnote{1} & 3,009 & 2,578 & 2,421 & 1,201 & 270 & 2,998 \\
Percentage & 100\% & 85.7\% & 80.5\% & 39.9\% & 9.0\% & 99.6\% \\
\bottomrule
\end{tabular}
\begin{tablenotes}[para,flushleft]
\footnotesize
\item[1] The Total row reports deduplicated repository counts rather than the direct sum of framework-level counts.
\end{tablenotes}
\end{threeparttable}%
}
\end{table}

\find{\textbf{Finding 2:} Among repositories with identified agent descriptions, 92.85\% still miss at least one key description component.}

\paragraph{Code Smell 3: Semantic Conflict in Agent Description.}
This code smell refers to inconsistent agent descriptions, where available components describe conflicting roles, goals, or behavioral expectations. We use GPT-5.5-assisted semantic judgment to assess whether the extracted description components are aligned. As shown in \autoref{tab:downstream_agent_description_components}, 2,998 out of 3,009 deduplicated repositories with identified agent descriptions exhibit semantic match, while only 11 repositories show semantic conflicts. These results indicate that direct semantic conflict is uncommon, although such conflicts still appear in a small number of downstream projects.

\find{\textbf{Finding 3:} Semantic conflicts are uncommon in downstream agent descriptions, but they still exist in a small number of reported projects.}

\begin{table*}[t]
\centering
\caption{Detected Self-Recovery Mechanisms in Downstream Agent Projects.}
\label{tab:framework_self_recovery_counts}
\resizebox{0.9\linewidth}{!}{
\begin{threeparttable}
\begin{tabular}{lccccccc}
\toprule
\textbf{Framework} & \textbf{Projects} & \textbf{Iteration} & \textbf{Retry} &
\makecell{\textbf{Termination}\\\textbf{Control}} &
\textbf{Checkpoint} & \makecell{\textbf{Any}\\\textbf{Mechanism}} &
\makecell{\textbf{No Detected}\\\textbf{Mechanism}} \\
\midrule
LangChain        & 5,877 & 447 & 49 & 1,136 & 533 & 1,362 & 4,515 \\
LangGraph        & 3,303 & 408 & 50 & 2,529 & 1,229 & 2,764 & 539 \\
CrewAI           & 1,737 & 284 & 54 & 72 & 0 & 297 & 1,440 \\
LlamaIndex       & 1,660 & 11 & 2 & 101 & 0 & 106 & 1,554 \\
AutoGen          & 842 & 265 & 0 & 351 & 33 & 429 & 413 \\
Haystack         & 737 & 5 & 2 & 4 & 0 & 8 & 729 \\
Semantic Kernel  & 286 & 14 & 0 & 15 & 0 & 15 & 271 \\
CAMEL            & 200 & 0 & 0 & 1 & 0 & 1 & 199 \\
AutoGPT          & 200 & 0 & 0 & 0 & 0 & 0 & 200 \\
MetaGPT          & 200 & 76 & 0 & 79 & 0 & 79 & 121 \\
\midrule
Total\tnote{1}   & 13,002 & 1,292 & 137 & 3,585 & 1,469 & 4,263 & 8,739 \\
Percentage       & 100\% & 9.94\% & 1.05\% & 27.57\% & 11.30\% & 32.79\% & 67.21\% \\
\bottomrule
\end{tabular}
\begin{tablenotes}[para,flushleft]
\footnotesize
\item[1] The Total row reports deduplicated repository counts rather than the direct sum of framework-level counts.
\end{tablenotes}
\end{threeparttable}
}
\end{table*}

\paragraph{Code Smell 4: Missing Self-Recovery Mechanisms.}
This code smell captures projects that do not configure mechanisms provided by popular frameworks for bounding, retrying, terminating, or resuming agent execution. We statically detect four types of popular-framework-provided mechanisms: iteration bounds, retry mechanisms, termination control, and checkpointing. As shown in \autoref{tab:framework_self_recovery_counts}, after deduplicating repositories across framework ecosystems, 32.79\% of projects adopt at least one detected self-recovery mechanism provided by popular frameworks, while 67.21\% do not adopt any detected self-recovery mechanism. Termination control is the most frequently adopted mechanism, appearing in 27.57\% of projects, followed by checkpointing at 11.30\%, iteration bounds at 9.94\%, and retry mechanisms at only 1.05\%.

\find{\textbf{Finding 4:} 67.21\% of downstream agent projects do not adopt any detected self-recovery mechanism provided by popular frameworks.}

\paragraph{Code Smell 5: Excessive Tools per Agent.}
This code smell refers to agents that expose overly large tool sets, which may increase prompt length, tool-selection ambiguity, and context competition. We use $\geq$20 tools per agent as a conservative threshold. As shown in \autoref{tab:tool_credential_defects}, 38 projects meet this threshold, corresponding to 0.79\% of the 4,821 projects with detected tool descriptions. This result suggests that excessive tool exposure is uncommon, but still appears in a small number of tool-rich downstream agent implementations.
\find{\textbf{Finding 5:} Excessive tool exposure is uncommon, but some downstream agents still expose tool sets large enough to introduce selection ambiguity and context overhead.}

\paragraph{Code Smell 6: Functional Overlap among Tools.}
This code smell captures cases where multiple tools available to the same agent provide overlapping functions, making tool selection less clear. We identify tool groups bound to the same agent and use GPT-5.5-assisted judgment, followed by conservative duplicate and self-pair filtering, to detect functional overlap within each group. As shown in \autoref{tab:tool_credential_defects}, 75 projects contain overlapping tool functions, corresponding to 11.85\% of projects with detected multi-tool groups. This result indicates that functional overlap is less prevalent than tool-interface underspecification, but remains a non-negligible tool-boundary problem among projects that expose multiple tools to agents.
\find{\textbf{Finding 6:} Functional overlap is not dominant overall, but it remains visible among downstream projects with multi-tool agent configurations.}

\paragraph{Code Smell 7: Missing Tool I/O Specification.}
This code smell refers to tool descriptions that do not explicitly specify expected inputs and outputs. We determine whether each extracted tool description provides sufficient input and output specification, and count a project as containing a code smell if any non-duplicate tool lacks such specifications. As shown in \autoref{tab:tool_credential_defects}, 2,676 projects lack explicit tool I/O specifications, corresponding to 55.51\% of projects with detected tool descriptions. This makes the missing tool I/O specification the most prevalent tool-related code smell in downstream projects.
\find{\textbf{Finding 7:} More than half of downstream agent projects with detected tool descriptions contain at least one tool without explicit input or output specification.}

\paragraph{Code Smell 8: Overly Verbose Tool Description.}
This code smell captures tool descriptions that may introduce unnecessary context overhead. We use 600 characters as a heuristic threshold for detecting overlong descriptions. As shown in \autoref{tab:tool_credential_defects}, 518 projects include at least one overlong tool description, corresponding to 10.74\% of projects with detected tool descriptions. Compared with missing I/O specifications, verbosity is less common, indicating that downstream tool descriptions more often lack necessary interface semantics than contain excessive detail.
\find{\textbf{Finding 8:} Overly verbose tool descriptions occur in a smaller but still observable fraction of downstream agent projects.}

\begin{table*}[t]
\centering
\caption{Detected Code Smells Related to Tools and Credentials in Downstream Agent Projects.}
\label{tab:tool_credential_defects}
\small
\setlength{\tabcolsep}{5pt}
\renewcommand{\arraystretch}{1.12}
\resizebox{0.8\linewidth}{!}{%
\begin{threeparttable}
\begin{tabular}{lccccc}
\toprule
\textbf{Framework} &
\multicolumn{2}{c}{\textbf{Tool-Design Code Smells}} &
\multicolumn{2}{c}{\textbf{Tool-Description Code Smells}} &
\multicolumn{1}{c}{\textbf{Credential Code Smell}} \\
\cmidrule(lr){2-3}
\cmidrule(lr){4-5}
\cmidrule(lr){6-6}
& \makecell{\textbf{Excessive}\\\textbf{Tools}}
& \makecell{\textbf{Functional}\\\textbf{Overlap}}
& \makecell{\textbf{Missing}\\\textbf{I/O Spec.}}
& \makecell{\textbf{Overlong}\\\textbf{Desc.}}
& \makecell{\textbf{Exposed}\\\textbf{Credentials}} \\
\midrule
LangChain        & 17 & 33 & 918 & 192 & 330 \\
LangGraph        & 16 & 28 & 782 & 241 & 122 \\
LlamaIndex       & 3  & 7  & 272 & 20  & 87  \\
CrewAI           & 1  & 3  & 416 & 45  & 71  \\
AutoGen          & 1  & 4  & 121 & 9   & 44  \\
Haystack         & 0  & 0  & 23  & 1   & 28  \\
Semantic Kernel  & 0  & -- & 89  & 4   & 6   \\
MetaGPT          & 0  & -- & 26  & 0   & 15  \\
CAMEL            & 0  & 0  & 18  & 6   & 15  \\
AutoGPT          & -- & -- & 11  & 0   & 6   \\
\midrule
Total\tnote{1}   & 38 & 75 & 2,676 & 518 & 640 \\
Percentage       & 0.79\% & 11.85\% & 55.51\% & 10.74\% & 4.92\% \\
\bottomrule
\end{tabular}
\begin{tablenotes}[para,flushleft]
\footnotesize
\item ``--'' indicates that no applicable framework-style tool records were extracted for the corresponding analysis. A total of 4,821 deduplicated repositories contain framework-style tool descriptions, among which 633 repositories contain multiple tools bound to the same agent or tool group. Percentages use 4,821 as the denominator for excessive tools, missing I/O specification, and overlong descriptions, 633 as the denominator for functional overlap, and 13,002 deduplicated reported repositories as the denominator for exposed credentials.
\item[1] The Total row reports deduplicated repository counts rather than the direct sum of framework-level counts.
\end{tablenotes}
\end{threeparttable}%
}
\end{table*}

\paragraph{Code Smell 9: Hard-Coded Credentials.}
This code smell refers to credentials embedded directly in source code, including API keys, access tokens, and other provider-specific secret strings. We statically scan repositories for high-confidence credential exposure by matching provider-shaped secret literals and credential fields bound to concrete string values. As shown in \autoref{tab:tool_credential_defects}, 640 deduplicated reported repositories contain exposed credentials, accounting for 4.92\% of the 13,002 deduplicated reported repositories. These cases indicate that hard-coded credentials remain a concrete security and maintainability risk in downstream agent projects.
\find{\textbf{Finding 9:} Hard-coded credentials still appear in downstream agent projects, affecting 640 deduplicated reported repositories.}

\paragraph{Code Smell 10: Missing Monitoring Mechanism.}

This code smell captures projects that do not adopt explicit observability mechanisms provided or supported by popular frameworks for agent execution. We detect monitoring through three documentation-based signal categories: framework-built-in callbacks or tracing parameters, external observability APIs, and framework-native monitoring platforms. Because a repository may use multiple monitoring mechanisms, these categories are not mutually exclusive. As shown in \autoref{tab:framework_monitoring_reliability}, only 14.52\% of deduplicated reported projects adopt at least one detected observability mechanism provided or supported by popular frameworks, including 8.43\% using built-in parameters, 4.00\% using external APIs, and 4.76\% using native monitoring platforms. Consequently, 85.48\% of reported downstream projects do not adopt any detected observability mechanism provided or supported by popular frameworks.

\begin{table*}[t]
\centering
\caption{Detected Monitoring Mechanisms in Downstream Agent Projects.}
\label{tab:framework_monitoring_reliability}
\resizebox{0.8\linewidth}{!}{%
\begin{threeparttable}
\begin{tabular}{lccccc}
\toprule
\textbf{Framework} & \textbf{Projects} & \makecell{\textbf{Built-in}\\\textbf{Param.}} & \makecell{\textbf{External}\\\textbf{API}} & \makecell{\textbf{Native}\\\textbf{Platform}} & \makecell{\textbf{Missing}\\\textbf{Monitoring}} \\
\midrule
LangChain        & 5,877 & 663 & 201 & 366 & 4,839 \\
LangGraph        & 3,303 & 236 & 187 & 339 & 2,686 \\
LlamaIndex       & 1,660 & 227 & 109 & 34  & 1,365 \\
CrewAI           & 1,737 & 166 & 107 & 47  & 1,487 \\
AutoGen          & 842   & 38  & 45  & 13  & 764   \\
Haystack         & 737   & 27  & 28  & 4   & 698   \\
Semantic Kernel  & 286   & 30  & 46  & 4   & 230   \\
MetaGPT          & 200   & 39  & 21  & 4   & 155   \\
CAMEL            & 200   & 5   & 8   & 2   & 188   \\
AutoGPT          & 200   & 10  & 5   & 1   & 187   \\
\midrule
Total\tnote{1}   & 13,002 & 1,096 & 520 & 619 & 11,114 \\
Percentage       & 100\% & 8.43\% & 4.00\% & 4.76\% & 85.48\% \\
\bottomrule
\end{tabular}
\begin{tablenotes}[para,flushleft]
\footnotesize
\item[1] The Total row reports deduplicated repository counts rather than the direct sum of framework-level counts.
\end{tablenotes}
\end{threeparttable}%
}
\end{table*}

\find{\textbf{Finding 10:} 85.48\% of reported downstream agent projects do not adopt any detected observability mechanism provided or supported by popular frameworks.}

\paragraph{Overall Concentration of Code Smells.}

The RQ3 results show that observable code smells are common in downstream agent projects and often accumulate across multiple engineering concerns. Across the 13,002 deduplicated reported projects, 3.21\% exhibit no detected code smell, while 21.46\% contain one type of code smell, 53.45\% contain two, 17.50\% contain three, and 4.38\% contain four or more. This distribution indicates that code smells in downstream projects are often combinational rather than isolated, with most affected projects concentrating on two or three detected code smell types.

\begin{figure}[pos=!htbp]
    \centering
    \includegraphics[width=0.6\linewidth]{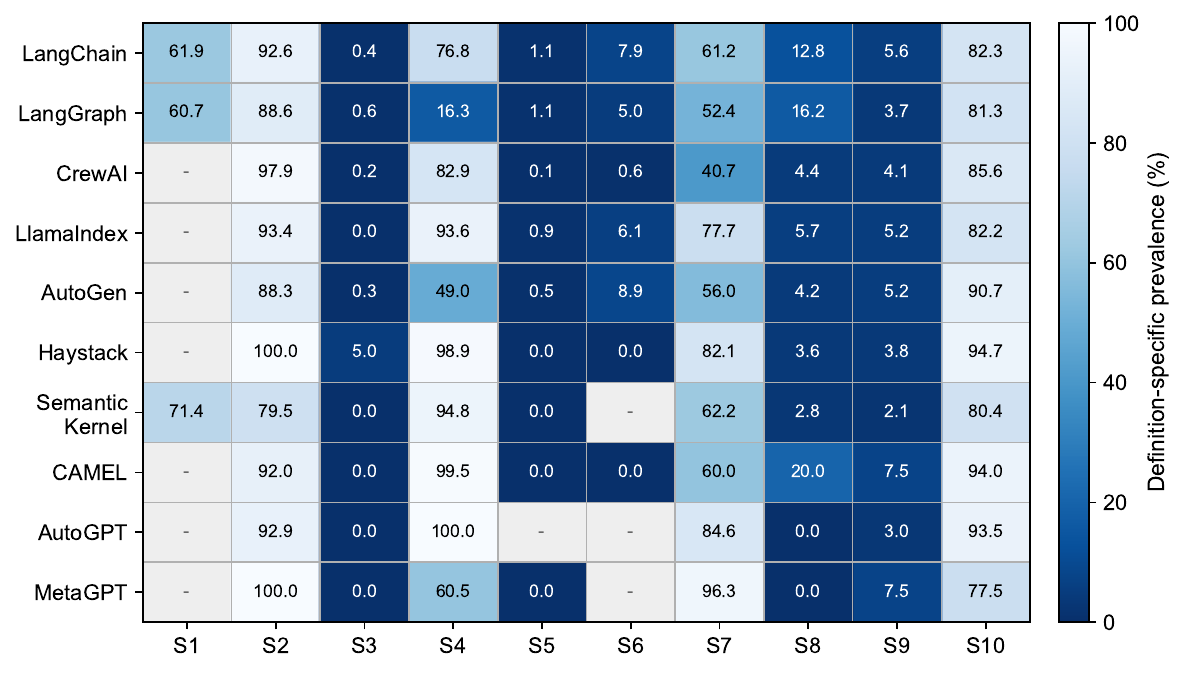}
    \caption{Observable Prevalence of Code Smells Across Popular Agent Frameworks. Each column uses the denominator defined for the corresponding code smell: S1 uses repositories with detected memory-management mechanisms; S2--S3 use repositories with identified agent-description evidence; S5, S7, and S8 use repositories with detected tool descriptions; and S6 uses repositories containing agents with multiple detected tools. Cells marked with ``-'' indicate that the framework has no applicable downstream records for the corresponding code smell.}
    \label{fig:bp_support_heatmap}
\end{figure}

\autoref{fig:bp_support_heatmap} complements this project-level concentration result by showing how the prevalence of the ten types of code smells varies across popular agent-framework ecosystems. The heatmap indicates that missing self-recovery mechanisms and missing monitoring mechanisms are the most consistently recurring project-level code smells across frameworks. Among projects that use framework parameters or documented APIs to define agent descriptions and tool descriptions, incomplete agent descriptions and missing tool I/O specifications are also prevalent. In contrast, semantic conflicts, excessive tool exposure, and functional tool overlap remain comparatively rare.

\section{Discussion}

\noindent \textbf{Implications.}
Our findings suggest that LLM agent frameworks should be evaluated not only by popularity or ecosystem size, but also by the extent to which they make robust construction practices explicit and easy to adopt. For framework developers, the uneven support observed in RQ2 indicates the need for stronger defaults and more integrated abstractions for memory control, agent description, self-recovery mechanisms, tool semantics, credential management, and monitoring. In particular, the widespread absence of self-recovery mechanisms and monitoring in downstream projects suggests that optional APIs alone may be insufficient; frameworks should provide clearer templates, safer default configurations, and built-in checks that guide developers toward reliable agent construction. For application developers, the RQ3 results show that code smells often arise from incomplete use of available framework capabilities rather than from missing framework functionality alone. Developers should therefore treat agent construction as an explicit software engineering activity: agent roles and objectives should be specified clearly, memory should preserve task-relevant information, tool interfaces should expose input/output semantics, self-recovery and monitoring mechanisms should be configured early, and credentials should be externalized. These practices are especially important because observable code smells are common across downstream projects, with 96.79\% of the 13,002 deduplicated reported projects containing at least one detected code smell.

\noindent \textbf{Limitations.}
This study has several limitations. First, our dataset is limited to public GitHub repositories and therefore does not capture private, commercial, or closed-source LLM agents. The findings should thus be interpreted as evidence about open-source development practice rather than the entire population of LLM agent applications. Second, downstream-project identification relies on GitHub search, import patterns, and dependency-graph signals. Although we combine these sources and filter irrelevant repositories, some framework usages may still be missed, especially when projects use dynamic imports, vendored code, or wrapper libraries. Third, several measurements rely on static analysis. Static detectors are suitable for large-scale repository mining, but they may miss dynamically configured behavior and may over-approximate risks that are mitigated elsewhere in the project. Fourth, some code smell categories require semantic judgment. Although we validate LLM-assisted assessments with human annotations, larger validation samples, additional annotators, and more detailed error analysis would further strengthen reliability. Finally, our analysis focuses on observable construction practices and does not directly measure runtime behavior, user impact, or production failures. Future work can extend this study by combining static analysis with dynamic execution traces, investigating developer decision-making through surveys or interviews, and examining how framework design choices affect maintainability, reliability, security, and task performance in real agent deployments.

\section{Related Work}

Prior studies related to this work can be broadly grouped into three lines: agent system design and development practices, safety and security analysis of LLM agents, and defect detection for LLM-integrated or agentic software.

\noindent \textbf{Agent System Design and Development Practices.}
Tao et al.~\cite{DBLP:conf/nips/0003ZWZ0C24} propose MAGIS, a role-based multi-agent system that coordinates agents to address GitHub issues. Zhou et al.~\cite{DBLP:conf/acl/0001SS25a} present MAM, which assigns specialized agents to collaborate on multimodal medical diagnosis. These systems illustrate how agent roles and collaboration are organized for particular applications, while our study examines construction practices supported by general-purpose frameworks and their downstream projects. Lyu et al.~\cite{DBLP:journals/corr/abs-2607-10856} study how practitioners build software engineering agents through interviews and a survey, identifying evaluation-driven development and challenges in assessing agent behavior. Their practitioner perspective complements our repository-based analysis of framework support and downstream practices.

\noindent \textbf{Safety and Security Risks of LLM Agents.}
A growing body of work studies the safety risks introduced when LLMs are deployed as agents with tool access, memory, retrieval, and external data sources. Ling et al.~\cite{DBLP:journals/corr/abs-2606-10749} synthesize research on agent security across threat surfaces, defenses, and evaluation, emphasizing information flow, delegated authority, and persistent state. Abdelnabi et al.~\cite{DBLP:conf/ccs/AbdelnabiGMEHF23} show that indirect prompt injection can compromise LLM-integrated applications by embedding malicious instructions into retrieved or external content. Follow-up benchmarks such as InjecAgent~\cite{DBLP:conf/acl/ZhanLYK24} and AgentDojo~\cite{DBLP:conf/nips/DebenedettiZBB024} evaluate indirect prompt-injection attacks against tool-integrated agents, revealing risks such as unsafe tool calls and private-data exfiltration. ToolEmu~\cite{DBLP:conf/iclr/RuanDWPZBDMH24} further evaluates high-stakes tool-use failures through an LM-emulated sandbox, while Agent-SafetyBench~\cite{DBLP:journals/corr/abs-2412-14470} and RedCode~\cite{DBLP:conf/nips/GuoLXZZ0SL24} broaden safety evaluation to interactive environments and code agents. Jailbreak studies also show that model-level safeguards can be bypassed by adversarial prompts, in-the-wild jailbreak templates, universal adversarial suffixes, and feature-specific prompt manipulations~\cite{DBLP:conf/ccs/ShenC0SZ24,DBLP:journals/corr/abs-2307-15043,DBLP:journals/corr/abs-2411-03343}. In framework-mediated settings, Poisoned LangChain~\cite{DBLP:journals/corr/abs-2406-18122} demonstrates that retrieval and framework pipelines can provide an indirect jailbreak channel through poisoned external knowledge bases. These studies primarily evaluate attack surfaces, adversarial behaviors, and safety failures after agents are deployed. In contrast, our study examines the construction layer before deployment, analyzing whether framework abstractions and downstream implementations provide adequate support for memory management, agent description, tool description, self-recovery mechanisms, credential management, and monitoring.

\noindent \textbf{Defect Detection and Reliability Analysis for LLM Agents.}
Beyond attack benchmarks, recent work has begun to detect vulnerabilities and defects in LLM-integrated and agentic software. Liu et al.~\cite{DBLP:conf/uss/Liu0LDCYYSLZ0025} propose an automatic detection technique for taint-style vulnerabilities in LLM agents, including risks triggered by malicious prompts and unsafe agent actions. Ning et al.~\cite{DBLP:journals/tse/NingCZLWFZZ26} define defect types for LLM agents and combine code property graphs with LLM-based analysis to detect workflow-level defects. Chen et al.~\cite{DBLP:journals/corr/abs-2607-15684} analyze issue reports involving failures at the boundary between model responses and agent harnesses, highlighting difficulties in reproducing failures and defining test oracles. These studies provide concrete techniques for detecting particular vulnerability or defect classes. Our study is complementary: rather than proposing a new detector for one security or workflow-defect category, we operationalize code smells from agent-construction best practices and measure their prevalence across downstream repositories built on popular agent frameworks. This allows us to connect framework-level design support with observable engineering risks in real-world agent development.

\section{Conclusion}

Our paper presents a large-scale empirical study of open-source LLM agent frameworks and their downstream ecosystems from a software engineering perspective. We analyzed 116 candidate frameworks, selected 10 representative frameworks, synthesized 14 agent-construction best practices, and operationalized seven of these practices into 10 observable code smells for downstream analysis. Our framework-level analysis shows that LLM agent frameworks have become important infrastructure for agentic software development, but their support for robust construction remains uneven: LangGraph provides the broadest aggregate support across the evaluated best-practice dimensions, followed closely by LangChain and CrewAI, while other frameworks concentrate on selected capabilities such as model access, memory, runtime resilience, planning, or monitoring. Our downstream analysis of 15,042 framework-project observations from a population of 73,014 repositories, corresponding to 13,002 deduplicated reported downstream projects after cross-framework deduplication, shows that code smells are widespread, with 96.79\% of deduplicated reported projects containing at least one code smell, 75.33\% containing at least two types of code smells, and 4.38\% containing four or more. These results reveal a persistent gap between framework-provided construction support and downstream implementation practice. We believe our findings can help researchers and developers better understand agent-construction risks and motivate clearer architectural guidance, safer framework defaults, and automated verification support for reliable and maintainable agentic software development.

\printcredits

\bibliographystyle{cas-model2-names}
\bibliography{main}

\end{document}